\documentclass[reqno]{amsart}
\usepackage{fullpage,amsfonts,amssymb,amsthm,mathrsfs,graphicx,color,framed,esint,stackrel,amsmath}
\usepackage{cancel,bm}
\usepackage{tikz}
\usetikzlibrary{decorations.markings}
\usetikzlibrary{decorations.markings,decorations.pathmorphing}

\numberwithin{equation}{section}

\usepackage{booktabs,longtable}
\usepackage[initials]{amsrefs}

\DeclareMathAlphabet\mathbfcal{OMS}{cmsy}{b}{n}

\usepackage{comment}

\usepackage[colorlinks=true, pdfstartview=FitV, linkcolor=blue, citecolor=blue, urlcolor=blue]{hyperref}
\newcommand{\be}{\begin{equation}}
\newcommand{\ee}{\end{equation}}
\newcommand{\bea}{\begin{eqnarray}}
\newcommand{\eea}{\end{eqnarray}}
\newcommand{\bes}{\begin{equation*}}
\newcommand{\ees}{\end{equation*}}
\newcommand{\beas}{\begin{eqnarray*}}
\newcommand{\eeas}{\end{eqnarray*}}

\renewcommand{\d}{{\mathrm d}}

\newcommand{\im}{\mathrm{i}}
\newcommand{\e}{\mathrm{e}}

\newtheorem{theo}{Theorem}[section]

\newtheorem{lem}[theo]{Lemma}
\newtheorem{rem}[theo]{Remark}
\newtheorem{problem}[theo]{Riemann-Hilbert Problem}

\newtheorem{prop}[theo]{Proposition}
\newtheorem{cor}[theo]{Corollary}

\DeclareFontFamily{U}{mathx}{}
\DeclareFontShape{U}{mathx}{m}{n}{<-> mathx10}{}
\DeclareSymbolFont{mathx}{U}{mathx}{m}{n}
\DeclareMathAccent{\widecheck}{0}{mathx}{"71}

\makeatletter
\renewcommand{\@setsubjclass}{%
  {\itshape Mathematics Subject Classification (2020):}%
  \enspace\@subjclass\@addpunct.%
}
\makeatother

\author{Dan Dai}
\address{Department of Mathematics,
City University of Hong Kong,
83 Tat Chee Avenue,
Kowloon Tong, Hong Kong, China}
\email{dandai@cityu.edu.hk}

\author{Han-Han Sheng}
\address{Department of Mathematics,
City University of Hong Kong,
83 Tat Chee Avenue,
Kowloon Tong, Hong Kong, China}
\email{hsheng@cityu.edu.hk}

\author{Fei Wei}
\address{Key Laboratory of Mathematics and
Information Networks, Ministry of Education,
Beijing University of Posts and
Telecommunications,
Beijing 102206, China}
\email{weif0831@gmail.com}



\begin{document}

\title{Toda Lattices and Isomonodromic Tau-Functions Associated with CUE Joint Moments}

\date{}

\maketitle
\begin{abstract}
We establish a Toda lattice equation
for a family of Painlev\'e~III$'$
tau-functions associated with joint
moments of characteristic polynomials
and their first derivatives in the
circular unitary ensemble (CUE).
The equation holds along every forward
orbit of the unit shift in the real
moment parameter $s$, throughout the
admissible range $s>-1/2$.
Our proof proceeds directly from the
limiting Riemann--Hilbert problem
introduced by Bothner and Wei. We further establish an explicit
relationship between the tau-functions associated with the
$x$-deformation of the same
Riemann--Hilbert problem
and the Bertola--Mo isomonodromic
tau-functions.
For nonnegative integer values of $s$,
the Toda recursion, together with
the explicit initial tau-functions
at $s=0$ and $s=1$, recovers the
known Bessel determinant representation.
\end{abstract}

\maketitle

\tableofcontents

\providecommand{\keywords}[1]
{ \textbf{Keywords:} #1 }

\section{Introduction}

Painlev\'e equations have long been closely connected with random matrix theory, providing exact descriptions of a range of spectral statistics. One celebrated example is the Tracy--Widom distribution, which describes the limiting distribution of the largest eigenvalue of the Gaussian unitary ensemble and admits a representation in terms of a solution of the Painlev\'e~II equation \cite{TracyWidom1994Airy}. Related connections occur at the hard edge of the Laguerre and Jacobi unitary ensembles, where gap probabilities associated with the Bessel kernel are expressed in terms of Painlev\'e~III \cite{TracyWidom1994Bessel}, and in the bulk scaling limit, where gap probabilities associated with the sine kernel are related to Painlev\'e~V \cite{JimboMiwaMoriSato1980,TracyWidom1994Fredholm}. More generally, Painlev\'e equations and their associated tau-functions arise in a variety of random matrix averages studied by Forrester and Witte \cite{ForresterWitte2001,ForresterWitte2002}.

More recently, Painlev\'e equations have also appeared in the study of joint moments of characteristic polynomials and their derivatives for some random matrix ensembles. For the circular unitary ensemble, connections between joint moments involving the characteristic polynomial and its first derivative and Painlev\'e equations have been studied in the works of Forrester and Witte \cite{ForresterWitte2006}, Basor et al.~\cite{BasorEtAl2019}, Bailey et al. \cite{Bailey2019}, Assiotis, Bedert, Gunes, and Soor \cite{AssiotisBedertGunesSoor2021}, and Bothner and Wei \cite{BothnerWei2026PainleveCUE}. Joint moments involving higher-order derivatives of CUE characteristic polynomials were developed by Keating and Wei \cite{KeatingWei2024II} and further studied by Assiotis, Gunes, Keating, and Wei \cite{AGKW}. 
For the unitary symplectic and orthogonal groups,
connections between the analogous joint moments
and Painlev\'e equations were studied by
Gunes \cite{Gunes2024},
Assiotis, Gunes, Keating, and Wei
\cite{assiotis2025joint},
and Assiotis, Bothner, Keating, Simm, and Wei
\cite{assiotis2026painlev}.
Joint moments of characteristic polynomials and their derivatives in the Circular Jacobi Ensemble, together with their Painlev\'e representations, were recently studied by Bothner and Wei \cite{BW2}.

The present paper is concerned with the Painlev\'e~III$'$ family arising from joint moments of the characteristic polynomial of a CUE random matrix and its first derivative. More precisely, let $\mathbb{U}(N)$ denote the group of $N\times N$ unitary matrices equipped with the normalized Haar measure $\mu_N$. For $A\in\mathbb{U}(N)$, with eigenvalues $\e^{\mathrm{i}\theta_1},\ldots,\e^{\mathrm{i}\theta_N}$, define
\[
Z_A(\theta)
:=
\prod_{j=1}^N
\left(1-\e^{\mathrm{i}(\theta_j-\theta)}\right),
\qquad
V_A(\theta)
:=
\exp\left\{
\frac{\mathrm{i}N}{2}(\theta+\pi)
-\frac{\mathrm{i}}{2}\sum_{j=1}^N\theta_j
\right\}Z_A(\theta).
\]
Then $V_A(\theta)$ is real-valued for real $\theta$ and satisfies
$
|V_A(\theta)|=|Z_A(\theta)|.
$
We consider the joint moments
\begin{equation}\label{i1}
F_N(s,h)
:=
\int_{\mathbb{U}(N)}
|V_A(0)|^{2(s-h)}
|V_A'(0)|^{2h}
\,\mathrm{d}\mu_N(A),
\qquad
\operatorname{Re}(h)>-\frac12,
\quad
\operatorname{Re}(s-h)>-\frac12,
\end{equation}
where the prime denotes differentiation with respect to $\theta$. The study of \eqref{i1} is motivated in part by its connection with moments of the Riemann zeta-function and its derivative on the critical line. When $h=0$, \eqref{i1} reduces to the moments of characteristic polynomials of Haar-distributed unitary matrices studied by Keating and Snaith \cite{keating2000random}. Their random matrix model led to a conjectural formula for the leading-order asymptotics of moments of the Riemann zeta-function on the critical line. In particular, it provided predictions for higher moments for which no general number-theoretic conjecture was previously available; see \cite{gonek2007hybrid} for theoretical evidence supporting this conjecture. Motivated by this connection, Hughes \cite{Hughes} proposed studying the large-$N$ asymptotics of \eqref{i1} for real $s$ and $h$ in the admissible range,
\bea\label{object}
F_{N}(s,h)\sim F(s,h)N^{s^2+2h}, \quad \textnormal{as} \quad N \rightarrow \infty,
\eea
with the aim of modelling the corresponding joint moments of the Hardy $\mathsf{Z}$-function and its derivative. Here, the Hardy $\mathsf{Z}$-function is a real-valued version of the Riemann zeta-function on the critical line, obtained by multiplying it by a suitable phase factor. Recently, Bothner and Wei \cite{BothnerWei2026PainleveCUE} obtained a Painlev\'e representation for the limiting coefficient $F(s,h)$. We recall below the part of \cite[Theorem~1.1]{BothnerWei2026PainleveCUE} that is relevant to the present paper.
\begin{theo}[Bothner--Wei]\label{thm:BothnerWei}
Let $s > -\tfrac{1}{2}$ and $0\leq h < s+\tfrac{1}{2}$. Equation \eqref{object} holds with 
\begin{equation*}
F(s,h)
= \frac{G^2(1+s)}{G(1+2s)} \times
\begin{cases}
(-1)^h \displaystyle\frac{\mathrm{d}^{2h}}{\mathrm{d}t^{2h}}
\exp\left[
\int_{0}^{t} v(z; s)\, \frac{\mathrm{d}z}{z}
\right]\bigg|_{t=0}, & h \in \mathbb{Z}_{\ge 0}\bigskip\\[1.0ex]
-\dfrac{2}{\pi} \sin(\pi h)\, \Gamma(2h - 2M)
\displaystyle\int_{0}^{\infty} \frac{\mathrm{d}^{2M+1}}{\mathrm{d}t^{2M+1}}
\exp\left[
\int_{0}^{t} v(z; s)\, \frac{\mathrm{d}z}{z}
\right]
\frac{\d t}{t^{2h-2M}}, & h \notin \mathbb{Z}_{\ge 0}
\end{cases},
\end{equation*}
where $G(z)$ is the Barnes' $G$-function, cf. \cite[$\S 5.17$]{NIST}, $\Gamma(z)$ is Euler's Gamma function, cf. \cite[$\S 5.2.1$]{NIST}, and $M\in\mathbb{Z}_{\geq 0}$  
such that $h\in (M, M+1)$.
The function $v(z)=v(z; s)$ satisfies the $\sigma$-Painlev\'e \textnormal{III}$'$ equation,
\begin{equation}\label{e42}
\left( z \frac{\mathrm{d}^2 v}{\mathrm{d}z^2} \right)^{\!2}
= \left( 4\left( \frac{\mathrm{d}v}{\mathrm{d}z} \right)^{\!2} - 1 \right)
\left( v + s^2 - z \frac{\mathrm{d}v}{\mathrm{d}z} \right) + s^2,\ \ \ \ \ \ z>0,\ \ s>-\frac{1}{2},
\end{equation} and it has the explicit form
\begin{equation}\label{e73repeat}
v(z; s)
= -\im \sqrt{z}\,
Q_1^{21}\left( 2\sqrt{z}, s \right)
+ \frac{1}{16} - s^2 - \frac{z}{2},
\end{equation}
where \(Q_1^{21}(x,s)\) is the \((2,1)\)-entry of \(Q_1(x,s)\) appearing in the unique solution of RHP \ref{PIIImodel}, see \eqref{A4}.
\end{theo}

In this paper, we derive a Toda lattice for
the tau-functions associated with the
one-parameter family of Painlev\'e~III$'$ solutions
$\{v(z;s)\}_{s>-\frac12}$ in
Theorem~\ref{thm:BothnerWei}, starting directly
from their Riemann--Hilbert characterization
given by RHP~\ref{PIIImodel}. For each $s>-\frac12$, we define a tau-function
$\widehat{\tau}_s(z)$, up to a nonzero multiplicative
constant, by
\begin{equation}
\label{eq:def-tau-v}
z\frac{\mathrm{d}}{\mathrm{d}z}
\log \widehat{\tau}_s(z)
=
v(z;s)+\frac{z}{2}.
\end{equation}
The tau-function $\widehat{\tau}_s$ admits a natural
isomonodromic interpretation. More precisely, let $\tau_s^{\mathrm{BM}}(x)$
denote the isomonodromic tau-function in the
sense of Bertola and Mo
\cite[Theorem~6.3, Eq.~(6.24)]{BertolaMo2005}, associated with the
$x$-deformation of the solution $Q(\zeta;x,s)$
of RHP~\ref{PIIImodel}. Then
\begin{equation}
\label{eq:intro-BM-tau-relation}
\widehat{\tau}_s(z)
=
C_s(2\sqrt{z})^{-2s^2}
\left[\tau_s^{\mathrm{BM}}(2\sqrt{z})\right]^{-1},
\qquad z>0,
\end{equation}
where $C_s$ is a nonzero constant independent of $z$;
see Proposition~\ref{repforjmutau} for details.
The freedom to choose the multiplicative normalization
of $\widehat{\tau}_s$ allows us to obtain the Toda
lattice equation in its standard form in
Theorem~\ref{thm:intro-toda} below.

Our main result is that, for each sequence $s_n=s_0+n$, the associated tau-functions can be normalized so that they satisfy the Toda lattice equation.

\begin{theo}[Toda lattice]
\label{thm:intro-toda}
Fix
\[
s_0\in\left(-\frac12,\frac12\right],
\qquad
s_n=s_0+n,
\qquad n\geq0.
\]
For each \(n\geq0\), let \(\widehat{\tau}_{s_n}(z)\) be a tau-function associated with the Painlev\'e~III$'$ solution \(v(z;s_n)\) through \eqref{eq:def-tau-v}. Then the tau-functions \(\widehat{\tau}_{s_n}\) can be normalized recursively in \(n\) so that 
\begin{equation}
\label{eq:intro-toda}
\frac{\mathrm{d}^2}{\mathrm{d}z^2}
\log\widehat{\tau}_{s_n}(z)
=
\frac{
\widehat{\tau}_{s_{n+1}}(z)
\widehat{\tau}_{s_{n-1}}(z)
}{
\widehat{\tau}_{s_n}(z)^2
},
\qquad n\geq1.
\end{equation}
\end{theo}

The proof is based directly on the Riemann--Hilbert problem \ref{PIIImodel}. We first
compare the solutions with parameters $s$ and $s+1$ and obtain a
discrete Schlesinger transformation whose Darboux matrix is expressed
in terms of a rank-one projector. This projector structure allows the residue relations of
the Lax pair to be reduced to scalar relations involving the
neighboring parameters $s-1$, $s$, and $s+1$. Combining the two adjacent
transformations
\[
s-1\longmapsto s,
\qquad
s\longmapsto s+1,
\]
with the continuous Lax pair, and using the residue relations at the
two finite singular points, leads to the differential--difference
identity
\[
z\frac{\mathrm{d}}{\mathrm{d}z}
\log\left(
z\,\frac{\mathrm{d}}{\mathrm{d}z} v(z;s)-v(z;s)
\right)
=
v(z;s+1)-2v(z;s)+v(z;s-1)+2.
\]
On the other hand, differentiating \eqref{eq:def-tau-v} with respect to $z$ gives
\[
z^2\frac{\mathrm{d}^2}{\mathrm{d}z^2}
\log\widehat{\tau}_s(z)
=
z\,\frac{\mathrm{d}}{\mathrm{d}z} v(z;s)-v(z;s)
.
\]
Comparing logarithmic derivatives then yields the Toda relation up to
a nonzero constant independent of $z$. Finally, using the
multiplicative normalization freedom of the tau-functions, these
constants can be removed recursively along the sequence
$s_n=s_0+n$, giving \eqref{eq:intro-toda}.

Toda lattice structures for Painlev\'e~III$'$ tau-functions have been
studied in connection with the affine Weyl group symmetries of the
Painlev\'e equations; see, in particular,
Okamoto~\cite{Okamoto1987PIII} and
Forrester--Witte~\cite{ForresterWitte2002}. In
\cite{ForresterWitte2002}, the Toda lattice is generated by the
Okamoto translation
\[
T_1:(v_1,v_2)\longmapsto(v_1+1,v_2+1).
\]
To compare this with the Painlev\'e~III$'$ family considered here,
introduce the change of variables
\[
t=4z,
\qquad
\sigma_{\mathrm{III}}(t)
=
-v(z;s)+\frac{z}{2}-s^2.
\]
A direct substitution into \eqref{e42} gives
\[
\left(t\sigma_{\mathrm{III}}''(t)\right)^2
+
\sigma_{\mathrm{III}}'(t)
\left(4\sigma_{\mathrm{III}}'(t)-1\right)
\left(
\sigma_{\mathrm{III}}(t)
-t\sigma_{\mathrm{III}}'(t)
\right)
-\frac{s^2}{16}
=0.
\]
Comparing this with the $\sigma$-Painlev\'e~III$'$ equation in the
normalization used by Forrester and Witte
\cite[Eq.~(4.7)]{ForresterWitte2002}, we obtain
\[
v_1v_2=0,
\qquad
(v_1-v_2)^2=4s^2.
\]
We choose the representative
\[
(v_1,v_2)=(2s,0).
\]
With this choice, the shift $s\mapsto s+1$ corresponds to
\[
(2s,0)\longmapsto(2s+2,0),
\]
which is different from the Okamoto $T_1$-direction
\[
(v_1,v_2)\longmapsto(v_1+1,v_2+1)
\]
used in \cite{ForresterWitte2002}. Thus the Toda lattice obtained in
Theorem~\ref{thm:intro-toda} runs along a different direction in the
Painlev\'e~III$'$ parameter lattice.

The notion of an isomonodromic tau-function was
introduced by Jimbo, Miwa, and Ueno
\cite{JimboMiwaUeno1981} in their general theory
of monodromy-preserving deformations of linear
differential systems with rational coefficients.
The theory was further developed by Jimbo and Miwa
\cite{JimboMiwa1981II} in connection with discrete
transformations and sequences of tau-functions.
Isomonodromic tau-functions also play an important
role in random matrix theory. For example, they are
closely related to partition functions and gap
probabilities. See, e.g.,
\cite{BertolaEynardHarnad2006,BothnerItsProkhorov2019,GisonniGravaRuzza2020}. The classical Jimbo--Miwa--Ueno theory was extended
by Bertola and Mo \cite{BertolaMo2005} to a class of
rational connections admitting resonant irregular
and Fuchsian singularities. In their work,
the isomonodromic tau-function is defined in terms
of spectral invariants of the underlying rational
connection.

We next investigate the relationship between
the isomonodromic tau-function of
Bertola and Mo
\cite[Theorem~6.3, Eq.~(6.24)]{BertolaMo2005}
and the tau-function $\widehat{\tau}_s$
defined in \eqref{eq:def-tau-v}. By Proposition~\ref{recallprop25}, the
unique solution $Q_s(\zeta):=Q(\zeta;x,s)$
of RHP~\ref{PIIImodel} satisfies the Lax
system \eqref{eq:BM-Lax-pair}, where
$U_s$ and $V_s$ are defined in
\eqref{eq:Um} and \eqref{eq:Vm},
respectively, and the remaining
coefficient matrices are specified in
Proposition~\ref{recallprop25}. Following \cite[Section~6, Eq.~(6.1)]
{BertolaMo2005}, the spectral curve
associated with the $\zeta$-equation
in \eqref{eq:BM-Lax-pair} is defined by
\[
\det\left(
yI-xF_\infty
-\frac{V_s}{\zeta}
-\frac{U_s}{\zeta+1}
\right)=0.
\]
Since the coefficient matrix is traceless,
this is equivalent to
\[
y^2=
\frac12\operatorname{Tr}
\left(
xF_\infty
+\frac{V_s}{\zeta}
+\frac{U_s}{\zeta+1}
\right)^2.
\]
As established in
Lemma~\ref{lem:BM-spectral-data},
the connection has a minimally resonant
irregular singularity at $\zeta=\infty$
of Poincar\'e rank one, with a single
Jordan block of size two in its leading
coefficient. Its only possible finite
singularities are the Fuchsian
singularities at $\zeta=0$ and $\zeta=-1$.
When $s=0$, the singularity at
$\zeta=-1$ is removable. For the normalized isomonodromic
deformations of
\cite[Corollary~5.7]{BertolaMo2005},
the associated tau-function is defined,
up to a nonzero multiplicative constant,
by the closed differential in
\cite[Theorem~6.3, Eq.~(6.24)]
{BertolaMo2005}.
In the present singularity configuration,
with the finite pole positions fixed,
this differential reduces to
\begin{equation}
\label{eq:BM-general-tau}
\d\log\tau^{\mathrm{BM}}
=
\sum_{J=1}^{2}
\frac1J
\operatorname*{res}_{P_\infty}
\left(
\zeta^{J/2}y\,\d\zeta
\right)\d t_J^\infty,
\end{equation}
where $P_\infty$ is the unique point
on the normalization of the spectral
curve lying above $\zeta=\infty$,
as established in Section \ref{sec:BM-tau-function},
and $t_J^\infty$, $J=1,2$, are the
isomonodromic times at infinity
specified in \eqref{eq:BM-bare-times}.
By \cite[Eq.~(6.25)]{BertolaMo2005},
these times satisfy
\[
t_J^\infty
=
-\operatorname*{res}_{P_\infty}
\left(
\zeta^{-J/2}y\,\d\zeta
\right),
\qquad J=1,2.
\]

The following proposition identifies
the relationship between the
Bertola--Mo isomonodromic tau-function
associated with the $x$-deformation
in \eqref{eq:BM-Lax-pair} and
$\widehat{\tau}_s$ defined by
\eqref{eq:def-tau-v}.

\begin{prop}[Isomonodromic tau-function]
\label{repforjmutau}
Let $s>-\frac12$, and let $Q(\zeta;x,s)$ denote
the unique solution of RHP~\ref{PIIImodel}.
Let $\tau_s^{\mathrm{BM}}(x)$ be the tau-function
defined, up to a nonzero multiplicative constant,
by restricting the spectral differential
\eqref{eq:BM-general-tau} to the $x$-deformation
of the $\zeta$-system in \eqref{A5}.
Then
\begin{equation}
\label{eq:BM-tau-derivative}
\frac{\d}{\d x}\log\tau_s^{\mathrm{BM}}(x)
=
-a(x,s)-\frac{1}{8x},
\qquad x>0,
\end{equation}
where $a(x,s)$ is defined in \eqref{ab}.
Consequently, the tau-function $\widehat{\tau}_s(z)$
defined by \eqref{eq:def-tau-v} satisfies
\begin{equation}
\label{eq:widehat-tau-BM-relation}
\widehat{\tau}_s(z)
=
C_s(2\sqrt z)^{-2s^2}
\left[\tau_s^{\mathrm{BM}}(2\sqrt z)\right]^{-1},
\qquad z>0,
\end{equation}
where $C_s$ is a nonzero constant independent of $z$
but depending on the multiplicative normalizations
of the two tau-functions. 
\end{prop}

Proposition~\ref{repforjmutau} identifies
the tau-functions appearing in
Theorem~\ref{thm:intro-toda} with the reciprocals
of the Bertola--Mo isomonodromic tau-functions,
up to explicit factors.
Thus, RHP~\ref{PIIImodel} gives rise both to
a continuous isomonodromic deformation in $x$
and to discrete Schlesinger transformations
$s\mapsto s+1$ that lead to the
Toda lattice equation \eqref{eq:intro-toda}.

The Toda lattice provides a recursive structure for the
Painlev\'e~III$'$ family $v(z;s)$. Indeed, along each sequence
$s_n=s_0+n$, two consecutive Painlev\'e solutions determine the
subsequent ones recursively. In the integer case
$s=m\in\mathbb{Z}_{\geq0}$, the first two members can be determined
explicitly from the Riemann--Hilbert problem. The Toda recursion
therefore generates the entire integer sequence. The integer sequence provides an explicit realization of
Theorem~\ref{thm:intro-toda}. In this case, the first member
corresponds to the explicit Bessel solution at $s=0$. Using this
solution together with the first Schlesinger step $0\mapsto1$, we
obtain
\begin{equation}
\label{eq:intro-a1}
a(x,1)
=
\frac{
I_1'(x)
}{
I_1(x)
}
+
\frac{7}{8x}
=
\frac{
I_0(x)
}{
I_1(x)
}
-\frac{1}{8x}.
\end{equation}
Here,  $a(x,s)$ is the
function defined in \eqref{ab} below by
\[
a(x,s)=-\im Q_1^{21}(x,s),
\] \(I_\nu\) denotes the modified Bessel function
of the first kind of order \(\nu\), cf.~\cite[\S 10.25]{NIST}, and
\(I_\nu'\) denotes differentiation with respect to its argument. This determines the first two tau-functions,
\[
\widehat{\tau}_0(z)=1,
\qquad
\widehat{\tau}_1(z)
=
z^{-1/2}I_1(2\sqrt z),
\]
and hence provides the initial data for the integer Toda sequence.
The Toda recursion then determines all subsequent tau-functions.

\begin{cor}[Integer sequence and Bessel determinant]
\label{cor:intro-bessel}
The tau-functions corresponding to
$s=m\in\mathbb{Z}_{\geq0}$ can be normalized so that
\[
\widehat{\tau}_0(z)=1,
\qquad
\widehat{\tau}_1(z)
=
z^{-1/2}I_1(2\sqrt z).
\]
For every $m\geq1$,
\begin{equation}
\label{eq:intro-bessel}
\widehat{\tau}_m(z)
=
z^{-m^2/2}
\det\left[
I_{j+k+1}(2\sqrt z)
\right]_{j,k=0}^{m-1}.
\end{equation}
Correspondingly, the associated Painlev\'e~III$'$ solution is given by
\begin{equation}
\label{eq:intro-v-bessel}
v(z;m)
=
z\frac{\mathrm{d}}{\mathrm{d}z}
\log\left(
\e^{-z/2}z^{-m^2/2}
\det\left[
I_{j+k+1}(2\sqrt z)
\right]_{j,k=0}^{m-1}
\right),
\qquad m\geq1.
\end{equation}
\end{cor}

The Bessel determinant representation in Corollary~\ref{cor:intro-bessel} is closely
related to earlier results for integer values of the parameter. In this
setting, the relevant Hankel determinant representation first appeared in
the work of Conrey, Rubinstein, and Snaith
\cite{conreyetal}, who expressed the leading coefficient
$F(s,s)$ appearing in \eqref{object}, for $s\in\mathbb{N}$, in terms
of an $s\times s$ Hankel determinant. Forrester and Witte
\cite{ForresterWitte2006}, building on their earlier
Painlev\'e~III$'$ tau-function theory \cite{ForresterWitte2002},
identified this Hankel determinant with a Painlev\'e~III$'$
tau-function. Basor et al.~\cite{BasorEtAl2019} started from
Winn's finite-$N$ Hankel determinant representation
in terms of Laguerre polynomials \cite{W} and
established its connection with a
$\sigma$-Painlev\'e~V equation via a
Riemann--Hilbert analysis. By taking an appropriate large-$N$ scaling limit,
they obtained a transition formula from this
determinant to a Hankel determinant of modified $I$-Bessel functions and related the latter to a
$\sigma$-Painlev\'e~III$'$ equation.

Here, we give an alternative derivation of the
Bessel determinant representation.
We work directly with RHP~\ref{PIIImodel}, which
characterizes the limiting Painlev\'e~III$'$
family $v(z;s)$, without relying on any finite-$N$
determinant representation.
For nonnegative integer values of $s$, the Toda
lattice equation in Theorem~\ref{thm:intro-toda},
together with the explicit initial data at $s=0$
and $s=1$, yields an explicit formula for the
tau-functions in terms of a Hankel determinant of modified $I$-Bessel functions.

\medskip

\noindent\textbf{Acknowledgements.} This project was initiated during the
International Conference on Applied Mathematics
2026, held at the City University of Hong Kong.
The authors would like to thank the conference
organisers for their warm and generous hospitality.

Dan Dai was partially supported by grants from the Research Grants Council of the Hong Kong Special Administrative Region, China [Project No. CityU 11306723, CityU 11301924 and CityU 11301225].

\medskip

\noindent\textbf{AI use declaration.} During the preparation of this manuscript,
the authors used ChatGPT (OpenAI) to assist
with language editing and improving the
presentation of mathematical arguments.
The authors take full responsibility for
the mathematical content and correctness
of the manuscript.

\section{Preliminaries}\label{sec:preliminaries}

In view of Theorem~\ref{thm:BothnerWei}, the Painlev\'e~III$'$ solution
$v(z;s)$ relevant to the joint moments \eqref{i1} is characterized by
a Riemann--Hilbert problem through the coefficient
$Q_1^{21}(x,s)$. In this section, we recall this Riemann--Hilbert
problem, introduced in \cite{BothnerWei2026PainleveCUE}, and collect
the properties needed in the subsequent analysis. In particular, we
recall the associated Lax pair. 
This Riemann--Hilbert formulation will serve as the starting point for the derivation of the Toda
lattice in the subsequent sections.

\medskip

\noindent\textbf{The Painlev\'e-III model problem.}
The following RHP is closely related to the one in \cite[Section $1.2$]{XZ}.
\begin{problem}\label{PIIImodel} Let $x\in(0,\infty)$ and $s>-\frac{1}{2}$. Find $Q(\zeta)=Q(\zeta;x,s)\in\mathbb{C}^{2\times 2}$ with the following properties:
\begin{enumerate}
	\item[(1)] $\zeta\mapsto Q(\zeta)$ is analytic for $\zeta\in\mathbb{C}\setminus\Sigma_Q$ where $\Sigma_Q=\bigcup_{j=1}^4\Sigma_j$ consists of the four oriented rays
	\begin{equation*}
		\Sigma_1:=(-1,0)\subset\mathbb{R},\ \ \ \ \ \Sigma_2:=\e^{\im\frac{5\pi}{3}}(0,\infty),\ \ \ \ \ \Sigma_3:=(0,\infty)\subset\mathbb{R},\ \ \ \ \ \Sigma_4:=\e^{\im\frac{\pi}{3}}(0,\infty),
	\end{equation*}
	and is shown in Figure \ref{figa}. On $\Sigma_Q\setminus\{-1,0\}$, $Q(\zeta)$ admits continuous limiting values $Q_{\pm}(\zeta)$ as we approach $\Sigma_Q\setminus\{-1,0\}$ from either side of $\mathbb{C}\setminus\Sigma_Q$.
	\item[(2)] The limiting values $Q_{\pm}(\zeta)$ on $\Sigma_Q\setminus\{-1,0\}$ satisfy $Q_+(\zeta)=Q_-(\zeta)G_Q(\zeta)$ with $G_Q(\zeta)=G_Q(\zeta;s)$ given by
	\begin{align}
		G_Q(\zeta)=\e^{-\im\pi s\sigma_3},\ \ \zeta\in\Sigma_1;&\hspace{1cm} G_Q(\zeta)=\begin{bmatrix}0&1\\ -1&0\end{bmatrix},\ \ \zeta\in\Sigma_3; \label{PIII-RHP-jump1} \\
		G_Q(\zeta)=\begin{bmatrix}1 & 0 \\ \e^{2\pi\im s}& 1\end{bmatrix},\ \ \zeta\in\Sigma_2;&\hspace{1cm} G_Q(\zeta)=\begin{bmatrix}1&0\\ \e^{-2\pi\im s} & 1\end{bmatrix},\ \ \zeta\in\Sigma_4. \label{PIII-RHP-jump2}
	\end{align}
	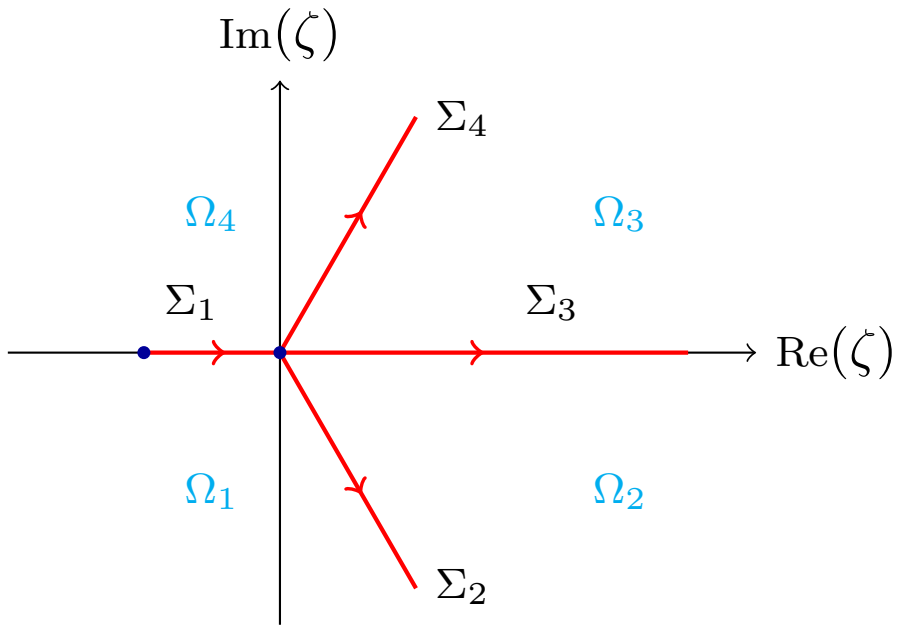
\begin{figure}[tbh]
	\begin{tikzpicture}[xscale=0.9,yscale=0.9]
	\draw [thick,red,decoration={markings,mark= at position 0.6 with {\arrow{>}}},postaction={decorate}] (0,0) -- (1,1.732050);
	\draw [thick,red,decoration={markings,mark= at position 0.6 with {\arrow{>}}},postaction={decorate}] (0,0) -- (1,-1.732050);
	 \draw [->] (-2,0) -- (3.5,0) node [right] {$\footnotesize{\textnormal{Re}(\zeta)}$};
        \draw [thick,red,decoration={markings,mark= at position 0.5 with {\arrow{>}}},postaction={decorate}] (0,0) -- (3,0);
  \draw [->] (0,-2) -- (0,2) node [above] {$\footnotesize{\textnormal{Im}(\zeta)}$};
  	\draw [thick,red,decoration={markings,mark= at position 0.6 with {\arrow{>}}},postaction={decorate}] (-1,0) -- (0,0);
  \draw [fill, color=blue!60!black] (-1,0) circle [radius=0.04];
  \draw [fill, color=blue!60!black] (0,0) circle [radius=0.04];
		\node [right] at (1,1.72) {{\footnotesize $\Sigma_4$}};
		\node [right] at (1,-1.72) {{\footnotesize $\Sigma_2$}};
		\node [above] at (2,0.1) {{\footnotesize $\Sigma_3$}};
		\node [above] at (-0.65,0.1) {{\footnotesize $\Sigma_1$}};
		\node [below] at (-0.5,-0.75) {{\footnotesize\textcolor{cyan}{ $\Omega_1$}}};
		\node [above] at (-0.5,0.75) {{\footnotesize\textcolor{cyan}{ $\Omega_4$}}};
		\node [above] at (2.5,0.75) {{\footnotesize\textcolor{cyan}{ $\Omega_3$}}};
		\node [below] at (2.5,-0.75) {{\footnotesize\textcolor{cyan}{ $\Omega_2$}}};
\end{tikzpicture}
\caption{The oriented jump contour $\Sigma_Q$ in the complex $\zeta$-plane. The (end)points $\zeta=0,-1$ are coloured in \textcolor{blue!60!black}{blue}. The sectors in between in \textcolor{cyan}{cyan}.}
\label{figa}
\end{figure}
	
	\item[(3)] Near $\zeta=-1$, $\zeta\mapsto Q(\zeta)$ is weakly singular in that, with some $\zeta\mapsto\widehat{Q}(\zeta)=\widehat{Q}(\zeta;x,s)$ analytic at $\zeta=-1$ and non-vanishing, $Q(\zeta)$ is of the form
	\begin{equation}\label{A1}
		Q(\zeta)=\widehat{Q}(\zeta)(\zeta+1)^{\frac{s}{2}\sigma_3},\ \ \zeta\in\mathbb{D}_{\epsilon}(-1),\ \ \ \ \ \ \textnormal{arg}(\zeta+1)\in(0,2\pi).
	\end{equation}
	\item[(4)] Near $\zeta=0$, $\zeta\mapsto Q(\zeta)$ is weakly singular in that, with some $\zeta\mapsto\widecheck{Q}(\zeta)=\widecheck{Q}(\zeta;x,s)$ analytic at $\zeta=0$ and non-vanishing, $Q(\zeta)$ is of the form
	\begin{equation}\label{A2}
		Q(\zeta)=\widecheck{Q}(\zeta)\zeta^{\frac{s}{2}\sigma_3}\mathcal{M}_j(\zeta),\ \ \zeta\in\Omega_j\cap\mathbb{D}_{\epsilon}(0),\ \ \ \ \ \ \textnormal{arg}\,\zeta\in(0,2\pi),
	\end{equation}
	with the piecewise defined, for $s\notin\mathbb{Z}_{\geq 0}$,
	\begin{equation} \label{eq:Q-zeta-0-first}
    \begin{split}
		\mathcal{M}_4(\zeta)=&\,\,\begin{bmatrix}1&\frac{\im}{2}\frac{\e^{\im\pi s}}{\sin(\pi s)}\\ 0 & 1\end{bmatrix},\ \ \ \ \ \mathcal{M}_3(\zeta)=\mathcal{M}_4(\zeta)\begin{bmatrix}1&0\\ -\e^{-2\pi\im s}& 1\end{bmatrix},\\
		 \mathcal{M}_1(\zeta)=&\,\,\mathcal{M}_4(\zeta)\e^{\im\pi s\sigma_3},\ \ \ \ \ \mathcal{M}_2(\zeta)=\mathcal{M}_1(\zeta)\begin{bmatrix}1&0\\ \e^{2\pi\im s}& 1\end{bmatrix}.
         \end{split}
	\end{equation}
	If $s\in\mathbb{Z}_{\geq 0}$, then \eqref{A2} holds
	with the piecewise defined
	\begin{equation} \label{eq:Q-zeta-0}
    \begin{split}
		\mathcal{M}_4(\zeta)=&\,\,\begin{bmatrix}1 & \frac{\im}{2\pi}\ln\zeta\\ 0 & 1\end{bmatrix},\ \ \ \ \ \mathcal{M}_3(\zeta)=\mathcal{M}_4(\zeta)\begin{bmatrix}1&0\\ -\e^{-2\pi\im s}& 1\end{bmatrix},\\
		 \mathcal{M}_1(\zeta)=&\,\,\mathcal{M}_4(\zeta)\e^{\im\pi s\sigma_3},\ \ \ \ \ \mathcal{M}_2(\zeta)=\mathcal{M}_1(\zeta)\begin{bmatrix}1&0\\ \e^{2\pi\im s}& 1\end{bmatrix}.
	\end{split}
	\end{equation}
	\item[(5)] As $\zeta\rightarrow\infty$ and $\zeta\notin\Sigma_Q$, $Q(\zeta)$ is normalized as follows,
	\begin{equation}\label{A4}
		Q(\zeta)=\bigg\{I+\sum_{k=1}^2Q_k(x,s)\zeta^{-k}+\mathcal{O}\big(\zeta^{-3}\big)\bigg\}\zeta^{\frac{1}{4}\sigma_3}\frac{1}{\sqrt{2}}\begin{bmatrix}1&1\\ -1&1\end{bmatrix}\e^{-\im\frac{\pi}{4}\sigma_3}\e^{-\im\varpi(\zeta;x)\sigma_3},
	\end{equation}
	with $Q_k(x,s)$ independent of $\zeta$ and the function $\varpi(\zeta;x):=x\zeta^{\frac{1}{2}}$, as well as all other fractional powers, defined with cut on $[0,\infty)\subset\mathbb{R}$ such that $\textnormal{arg}\,\zeta\in(0,2\pi)$.
\end{enumerate}	
\end{problem}

\begin{prop}\label{Fredana} Let $x\in(0,\infty)$ and $s>-\frac{1}{2}$. Then RHP \ref{PIIImodel} admits a unique solution $Q(\zeta)=Q(\zeta;x,s)\in\mathbb{C}^{2\times 2}$.
\end{prop}
\begin{proof}
    This result is proved in \cite[Proposition A.2]{BothnerWei2026PainleveCUE}.
\end{proof}

\begin{rem}\label{mero} A more refined analysis, invoking the analytic Fredholm alternative of \cite{Zhou1989RiemannHilbert}, reveals that RHP \ref{PIIImodel}, given $2s>-1$, is solvable for all $\textnormal{Re}(x)>0$ away from a discrete set that is disjoint from $(0,\infty)\subset\mathbb{R}$. In particular $Q(\zeta;x,s)$ is meromorphic in $x$ in the half-plane $\textnormal{Re}(x)>0$.

\end{rem}

The uniqueness of the solution of RHP \ref{PIIImodel} imposes symmetry constraints on the same problem. We list one of those relations below.
\begin{cor} Suppose $Q(\zeta)=Q(\zeta;x,s)\in\mathbb{C}^{2\times 2}$ solves RHP \ref{PIIImodel} for $x\in(0,\infty)$ and $s>-\frac{1}{2}$. Then
\begin{equation*}
	Q(\zeta;x,s)=\sigma_3\overline{Q(\bar{\zeta};x,s)}\sigma_3,\ \ \ \zeta\in\mathbb{C}\setminus\Sigma_Q,
\end{equation*}
which yields $Q_1^{11}(x,s),Q_1^{22}(x,s)\in\mathbb{R}$ and $Q_1^{21}(x,s),Q_1^{12}(x,s)\in\im\mathbb{R}$, in particular. Moreover, it yields
\begin{equation*}
	\widehat{Q}(-1)=\sigma_3\overline{\widehat{Q}(-1)}\e^{-\im\pi s\sigma_3}\sigma_3.
\end{equation*}
\end{cor}

As the jump matrices $G_Q(\zeta;s)$ in \eqref{PIII-RHP-jump1} and \eqref{PIII-RHP-jump2} are independent of $\zeta$ and $x$, we obtain the following Lax pair from RHP \ref{PIIImodel}.
\begin{prop}\label{recallprop25} Suppose $Q(\zeta)=Q(\zeta;x,s)\in\mathbb{C}^{2\times 2}$ solves RHP \ref{PIIImodel} for $x\in(0,\infty)$ and $s>-\frac{1}{2}$. Then
\begin{equation}\label{A5}
	\frac{\partial Q}{\partial\zeta}(\zeta)=\bigg\{xF_{\infty}+\frac{F_0}{\zeta}+\frac{F_1}{\zeta+1}\bigg\}Q(\zeta),\ \ \ \ \ \frac{\partial Q}{\partial x}(\zeta)=\Big\{\zeta G_{\infty}+G_0\Big\}Q(\zeta),	
\end{equation}
with $\zeta$-independent coefficients
\begin{equation} \label{eq:prop2.5-F0F1}
	F_{\infty}=\frac{1}{2}G_{\infty}=\frac{\im}{2}\sigma_+,\ \ \ \ \ F_0=\frac{1}{2}\begin{cases}s\,\widecheck{Q}(0)\sigma_3\widecheck{Q}(0)^{-1},&s\neq 0\smallskip\\
	\frac{\im}{\pi}\widecheck{Q}(0)\sigma_+\widecheck{Q}(0)^{-1},&s=0\end{cases},\ \ \ \ \ F_1=\frac{s}{2}\widehat{Q}(-1)\sigma_3\widehat{Q}(-1)^{-1},
\end{equation}
\begin{equation*}
	G_0=\im\sigma_-+\im\big[Q_1,\sigma_+\big];\hspace{1.5cm}\sigma_-=\begin{bmatrix}0&0\\ 1 & 0\end{bmatrix},\ \ \sigma_+=\begin{bmatrix}0&1\\ 0 & 0\end{bmatrix},
\end{equation*}
that are expressed in terms of the data occurring in conditions $(3),(4)$ and $(5)$ of RHP \ref{PIIImodel}. The same coefficients satisfy the constraints
\begin{equation}\label{A6}
	F_0+F_1=\frac{1}{4}\sigma_3+\frac{x}{2}G_0,\ \ \ \ \ \ \  \det F_0=\det F_1=-\frac{1}{4}s^2.
\end{equation}
Moreover, parametrising the entries of $G_0$ and $F_1$ in the following $(x,s)$-dependent fashion,
\begin{equation}\label{ab}
	a:=-\im Q_1^{21}=G_0^{11}=-G_0^{22}\in\mathbb{R},\hspace{1cm} b:=\im\big(Q_1^{11}-Q_1^{22}\big)=G_0^{12}\in\im \mathbb{R},
\end{equation}
\begin{equation*}
	p:=F_1^{11}=-F_1^{22}\in\mathbb{R},\hspace{1cm}q:=F_1^{12}\in\im\mathbb{R},\hspace{1cm}r:=F_1^{21}\in\im\mathbb{R},
\end{equation*}
we also record the following constraints
\begin{equation}\label{A7}
	a^2+\frac{\d a}{\d x}=-\im b,\ \ \ \ \ (-\im r)=\frac{1}{2}\frac{\d}{\d x}(xa),\ \ \ \ \ \ 4\big(p^2+qr\big)=s^2.
\end{equation}
\end{prop}

\begin{cor}\label{PcorIII} Compatibility of system \eqref{A5} is equivalent to the coupled ODE system
\begin{equation} \label{eq:couple-ode-1}
	\frac{\d p}{\d x}=-\im(r+q)+br,\ \ \ \ \ \frac{\d q}{\d x}=2\im p+2(aq-bp),\ \ \ \ \ \frac{\d r}{\d x}=2(\im p-ar),
\end{equation}
\begin{equation} \label{eq:couple-ode-2}
	\frac{\d}{\d x}(xa)=-2\im r,\ \ \ \ \ \ \frac{\d}{\d x}(xb)=4\im p-b.
\end{equation}
\end{cor}
\section{A discrete Schlesinger transformation in the parameter $s$}
\label{sec:Schlesinger}

The Riemann--Hilbert problem recalled in Section~\ref{sec:preliminaries}
provides not only the continuous deformation in the variable $x$
through the Lax pair \eqref{A5}, but also a natural discrete
transformation in the parameter $s$. Indeed, the local behaviors at
the two finite singular points show that the shift
\[
s\longmapsto s+1
\]
changes the corresponding characteristic exponents by
$\pm\frac12$. This leads to an elementary two-point Schlesinger
transformation relating the Riemann--Hilbert solutions with parameters
$s$ and $s+1$. The following lemma gives the transformation explicitly.

\begin{lem}
\label{lem:Schlesinger_general}
Let $x>0$ and $s>-\frac12$, and let
$Q(\zeta;x,s)$ denote the unique solution of
RHP~\ref{PIIImodel}, with $Q_1(x,s)$ defined by the expansion
\eqref{A4} at infinity. Then
\begin{equation}
\label{eq:Schlesinger-general}
Q(\zeta;x,s+1)
=
\frac{1}{\sqrt{\zeta(\zeta+1)}}
\bigl(\zeta I+\mathcal P_{s+1}\bigr)
Q(\zeta;x,s),
\end{equation}
where
\begin{equation}
\label{eq:Ps-general}
\mathcal P_{s+1}
=
\frac{1}{2}I
+
Q_1(x,s+1)-Q_1(x,s).
\end{equation}
Moreover,
\begin{equation}
\label{eq:Ps-tr-det}
\operatorname{Tr}\mathcal P_{s+1}=1,
\qquad
\det\mathcal P_{s+1}=0.
\end{equation}
Consequently,
\begin{equation} \label{eq:Ps-square}
    \mathcal P_{s+1}^2=\mathcal P_{s+1},
\end{equation}
and hence $\mathcal P_{s+1}$ is a rank-one projector.
\end{lem}
\begin{proof}
Let
\[
f(\zeta):=\sqrt{\zeta(\zeta+1)},
\]
where the branch is chosen to be analytic in
$\mathbb C\setminus[-1,0]$ and normalized by
\begin{equation}
\label{eq:f-infinity}
f(\zeta)
=
\zeta+\frac{1}{2}+O(\zeta^{-1}),
\qquad
\zeta\to\infty.
\end{equation}
In particular,
\[
f_+(\zeta)=-f_-(\zeta),
\qquad
\zeta\in(-1,0).
\]
Define
\begin{equation}
\label{eq:def-Rs}
R_s(\zeta)
:=
f(\zeta)
Q(\zeta;x,s+1)
Q(\zeta;x,s)^{-1}.
\end{equation}

We show that $R_s$ extends to an entire matrix-valued function. We first check its jumps. On $\Sigma_2$ and $\Sigma_4$, the jump
matrices depend on $s$ only through $\e^{\pm2\pi\im s}$, and hence
\[
G_Q(\zeta;s+1)=G_Q(\zeta;s).
\]
The jump matrix on $\Sigma_3$ is independent of $s$. Since $f$ has
no jump across $\Sigma_2\cup\Sigma_3\cup\Sigma_4$, it follows that
$R_s$ has no jump there. On $\Sigma_1=(-1,0)$, we have $G_Q(\zeta;s)
=
\e^{-\im\pi s\sigma_3}$, and therefore
\[
G_Q(\zeta;s+1)
=
\e^{-\im\pi(s+1)\sigma_3}
=
-G_Q(\zeta;s).
\]
Together with $f_+=-f_-$ on $(-1,0)$, this gives
\[
\begin{aligned}
(R_s)_+
&=
f_+
Q_-(\zeta;x,s+1)
G_Q(\zeta;s+1)
G_Q(\zeta;s)^{-1}
Q_-(\zeta;x,s)^{-1}
\\
&=
(-f_-)
Q_-(\zeta;x,s+1)
(-I)
Q_-(\zeta;x,s)^{-1}
\\
&=
(R_s)_-.
\end{aligned}
\]
Thus, $R_s$ has no jump across $\Sigma_Q$. 

It remains to examine the possible singularities at
$\zeta=-1$ and $\zeta=0$. Near $\zeta=-1$, by the local behavior of RHP~\ref{PIIImodel} in \eqref{A1}, we have
\[
\begin{aligned}
R_s(\zeta)
&=
\widehat Q_{s+1}(\zeta)
\left[
f(\zeta) (\zeta+1)^{\frac12\sigma_3}
\right]
\widehat Q_s(\zeta)^{-1},
\end{aligned}
\]
where $\widehat Q_s$ is analytic and invertible at $\zeta = -1$. Since $f(\zeta)=O((\zeta+1)^{\frac12})$ as $\zeta \to -1$,
we have
\[
f(\zeta)(\zeta+1)^{\frac12\sigma_3}
=
\begin{pmatrix}
O(\zeta + 1)&0\\
0&O(1)
\end{pmatrix}, \qquad \zeta \to -1.
\]
Thus, $R_s$ is bounded near $\zeta=-1$, and hence the singularity
at $\zeta=-1$ is removable. 

We now consider $\zeta=0$. Recalling the local behavior of RHP~\ref{PIIImodel} in \eqref{A2}, we have, in each sector $\Omega_j$,
\[
Q(\zeta;x,s)
=
\widecheck Q_s(\zeta)
\zeta^{\frac{s}{2}\sigma_3}
\mathcal M_j(\zeta;s),
\]
where $\widecheck Q_s$ is analytic and invertible at the origin. It is also straightforward to see from \eqref{eq:Q-zeta-0-first} and \eqref{eq:Q-zeta-0} that 
\begin{equation}
\label{eq:Mj-shift}
\mathcal M_j(\zeta;s+1)
=
\varepsilon_j\mathcal M_j(\zeta;s),
\qquad
\varepsilon_1=\varepsilon_2=-1,
\qquad
\varepsilon_3=\varepsilon_4=1.
\end{equation}
Then, by the definition of $R_s$ in \eqref{eq:def-Rs}, we have, for $\zeta\in\Omega_j$,
\[
\begin{aligned}
R_s(\zeta)
&=
f(\zeta)
\widecheck Q_{s+1}(\zeta)
\zeta^{\frac{s+1}{2}\sigma_3}
\mathcal M_j(\zeta;s+1)
\mathcal M_j(\zeta;s)^{-1}
\zeta^{-\frac{s}{2}\sigma_3}
\widecheck Q_s(\zeta)^{-1}
\\
&=
\varepsilon_j
\widecheck Q_{s+1}(\zeta)
\left[
f(\zeta)\zeta^{\frac12\sigma_3}
\right]
\widecheck Q_s(\zeta)^{-1}.
\end{aligned}
\]
Since $f(\zeta)=O(\zeta^{1/2})$ as $\zeta\to0$, we have
\[
f(\zeta)\zeta^{\frac12\sigma_3}
=
\begin{pmatrix}
O(\zeta)&0\\
0&O(1)
\end{pmatrix}, \qquad \zeta \to 0.
\]
Therefore, $R_s$ is also bounded near $\zeta=0$ in every sector
$\Omega_j$. Hence, the singularity at $\zeta=0$ is removable. We conclude that $R_s$ is entire. 

Finally, using the behavior of $Q(\zeta;x,s)$ at
infinity in \eqref{A4}, we have
\[
\begin{aligned}
Q(\zeta;x,s+1)Q(\zeta;x,s)^{-1}
&=
I+
\frac{Q_1(x,s+1)-Q_1(x,s)}{\zeta}
+
O(\zeta^{-2}).
\end{aligned}
\]
Combining this with \eqref{eq:f-infinity}, we obtain
\[
\begin{aligned}
R_s(\zeta)
&=
\zeta I
+
\frac{1}{2}I
+
Q_1(x,s+1)-Q_1(x,s)
+
O(\zeta^{-1}), \qquad \zeta \to \infty.
\end{aligned}
\]
Hence, $R_s(\zeta)-\zeta I$ is entire and bounded at infinity. By Liouville's theorem, we get
\[
R_s(\zeta)
=
\zeta I+\mathcal P_{s+1},
\]
where $\mathcal P_{s+1}$ is given in \eqref{eq:Ps-general}. This proves \eqref{eq:Schlesinger-general}.

Finally, since the RHP solution is unimodular $\det Q(\zeta;x,s)\equiv1$, we have from \eqref{eq:def-Rs} that
\[
\det R_s(\zeta)
=
f(\zeta)^2
=
\zeta(\zeta+1).
\]
On the other hand,
\[
\det(\zeta I+\mathcal P_{s+1})
=
\zeta^2
+
\zeta\,\operatorname{Tr}\mathcal P_{s+1}
+
\det\mathcal P_{s+1}.
\]
Comparing coefficients in the above two formulas gives us \eqref{eq:Ps-tr-det}. The Cayley--Hamilton theorem then yields \eqref{eq:Ps-square}. 

This finishes the proof of the lemma.
\end{proof}

\subsection{Discrete Schlesinger transformations
and the Toda equation}
\label{subsec:Schlesinger}

We begin with an elementary linear algebra lemma
that will be used to derive the residue relations
associated with the discrete Schlesinger
transformations.

\begin{lem}[Intertwining relation for projectors]
\label{lem:rank-one-intertwining}
Let $A,B\in\mathbb{C}^{n\times n}$ and let
$P\in\mathbb{C}^{n\times n}$ be a projector of
rank $r\geq1$, that is,
\[
P^2=P,
\qquad
\operatorname{rank}P=r.
\]
Suppose that
\begin{equation}
\label{eq:rank-one-intertwining}
BP-PA=cP,
\qquad c\in\mathbb{C}.
\end{equation}
Then there exist matrices
$X\in\mathbb{C}^{n\times r}$,
$Y\in\mathbb{C}^{r\times n}$, and
$C\in\mathbb{C}^{r\times r}$ such that
\begin{equation}
\label{eq:rank-one-eigen-relations}
PA=XCY,
\qquad
BP=X(C+cI_r)Y.
\end{equation}
In particular,
\begin{equation} \label{eq:lemma-spec}
\operatorname{spec}(C)
\subseteq\operatorname{spec}(A),
\qquad
\operatorname{spec}(C+cI_r)
\subseteq\operatorname{spec}(B).
\end{equation}
\end{lem}

\begin{proof}
Since $P$ is a projector of rank $r$, there exist
matrices $X\in\mathbb{C}^{n\times r}$ and
$Y\in\mathbb{C}^{r\times n}$ such that
\begin{equation}
    P=XY, \qquad YX=I_r.
\end{equation}
Substituting this factorization into
\eqref{eq:rank-one-intertwining}, we obtain
\begin{equation}
\label{xya}
(BX-cX)Y=XYA.
\end{equation}
Multiplying \eqref{xya} on the right by $X$
and using $YX=I_r$, we find
\begin{equation}\label{BX}
BX=X(C+cI_r),
\qquad C:=YAX.
\end{equation}
The above formula gives us 
\[BP=BXY=X(C+cI_r)Y,\]
which is the second identity in \eqref{eq:rank-one-eigen-relations}. In addition, substituting \eqref{BX} back into \eqref{xya} also yields
\[
PA=XYA=XCY,
\]
which is the first identity in \eqref{eq:rank-one-eigen-relations}.

Finally, multiplying both sides of the above equation on the left by $Y$ and using $YX=I_r$, we have
\begin{equation}\label{YA}
YA=CY.
\end{equation}
Let $\lambda\in\operatorname{spec}(C)$,
and let $\mathbf v,\mathbf w \in\mathbb{C}^r$ be nonzero
vectors satisfying
\[
C \mathbf v=\lambda \mathbf v,
\qquad
\mathbf w^T C=\lambda \mathbf w^T.
\]
It follows from \eqref{BX} and \eqref{YA} that
\[
\mathbf w^T YA=\lambda \mathbf w^T Y,
\qquad
B(X \mathbf v)=(\lambda+c)X \mathbf v.
\]
Since $YX=I_r$, both $\mathbf w^T Y$ and $X \mathbf v$
are nonzero. Hence, we get
\[
\lambda\in\operatorname{spec}(A),
\qquad
\lambda+c\in\operatorname{spec}(B),
\]
which establishes the desired spectral inclusions in \eqref{eq:lemma-spec}. 

This finishes the proof of the lemma. 
\end{proof}
\subsection{Proof of the Toda lattice theorem}
\label{subsec:Toda}

Equipped with Lemma~\ref{lem:rank-one-intertwining},
we are now in a position to prove
Theorem~\ref{thm:intro-toda}.
The proof relies on two adjacent discrete
Schlesinger transformations and their
compatibility with the continuous Lax system.
The rank-one projector structure of the
corresponding Darboux matrices, together with
Lemma~\ref{lem:rank-one-intertwining}, allows us
to reduce the matrix residue relations to
scalar identities, from which the Toda lattice
equation is derived.

\begin{proof}[Proof of Theorem~\ref{thm:intro-toda}]
Fix $s>\frac12$. We write
\[
Q_s(\zeta):=Q(\zeta;x,s),
\qquad
G_s:=G_0(x,s), \qquad a_{s}:=a(x,s),
\]
where $Q(\zeta;x,s)$ is the solution of RHP~\ref{PIIImodel},
$G_0(x,s)$ is the coefficient matrix appearing in the $x$-part of
the Lax pair in Proposition~\ref{recallprop25}, and $a(x,s)$ is the
function defined in \eqref{ab} by
\[
a(x,s)=-\im Q_1^{21}(x,s).
\]
Then, the second equation in the Lax pair \eqref{A5} is
\begin{equation}
\label{eq:x-Lax-Qm}
\frac{\partial Q_s}{\partial x}
=
\bigl(\zeta G_\infty+G_s\bigr)Q_s
\end{equation}
with
\[
G_\infty=\im\sigma_+,
\qquad
G_s=
\begin{pmatrix}
a_s&b_s\\
\im&-a_s
\end{pmatrix}.
\]

\medskip
\noindent\emph{Step 1: Two adjacent Schlesinger transformations.} Since $s>\frac12$, both shifts
\[
s-1\longmapsto s,
\qquad
s\longmapsto s+1
\]
remain in the admissible range $(-\frac12,\infty)$. By
Lemma~\ref{lem:Schlesinger_general}, we have
\begin{equation}
\label{eq:discrete-Schlesinger}
Q_s(\zeta)
=
\frac{1}{\sqrt{\zeta(\zeta+1)}}
\bigl(\zeta I+\mathcal P_s\bigr)Q_{s-1}(\zeta),
\end{equation}
where $\mathcal P_s$ is also a rank-one projector given in \eqref{eq:Ps-general} with $s+1$ replaced by $s$.
Since $\det Q_s\equiv1$, the coefficient $Q_1(x,s)$ is traceless.
Writing
\[
\Delta a_s:=a_s-a_{s-1},
\qquad
\Delta b_s:=b_s-b_{s-1},
\qquad
\Delta c_s:=c_s-c_{s-1}
\]
we have
\begin{equation}
\label{eq:Pm-entries}
\mathcal P_s
=
\begin{pmatrix}
\dfrac12-\dfrac{\im}{2}\Delta b_s
&
\Delta c_s\\[2mm]
\im\Delta a_s
&
\dfrac12+\dfrac{\im}{2}\Delta b_s
\end{pmatrix}.
\end{equation}
Differentiating \eqref{eq:discrete-Schlesinger} with respect to $x$
and using \eqref{eq:x-Lax-Qm}, we obtain
\begin{align}
\label{eq:x-discrete-compatibility-full}
\mathcal P_s'
+
(\zeta I+\mathcal P_s)
(\zeta G_\infty+G_{s-1})
=
(\zeta G_\infty+G_s)
(\zeta I+\mathcal P_s).
\end{align}
Comparing the coefficients of $\zeta$ and the constant terms gives
\begin{equation}
\label{eq:discrete-compatibility-G}
G_s-G_{s-1}
=
\mathcal P_sG_\infty-G_\infty\mathcal P_s
\end{equation}
and
\begin{equation}
\label{eq:discrete-compatibility-P}
\mathcal P_s'
=
G_s\mathcal P_s-\mathcal P_sG_{s-1}.
\end{equation}
\medskip
\noindent\emph{Step 2: Residue relations.}
By Proposition~\ref{recallprop25}, the first equation in the Lax pair \eqref{A5} is
\begin{equation}
\label{eq:zeta-Lax-Toda}
\frac{\partial Q_s}{\partial\zeta}
=
\left(
xF_\infty
+\frac{V_s}{\zeta}
+\frac{U_s}{\zeta+1}
\right)Q_s,
\end{equation}
where
\begin{equation}
\label{eq:Um}
U_s=
\begin{pmatrix}
p_s&q_s\\
r_s&-p_s
\end{pmatrix},
\end{equation}
and
\begin{equation}
\label{eq:Vm}
V_s=
\begin{pmatrix}
\frac14+\frac{x}{2}a_s-p_s
&
\frac{x}{2}b_s-q_s\\[1mm]
\frac{\im x}{2}-r_s
&
-\frac14-\frac{x}{2}a_s+p_s
\end{pmatrix}.
\end{equation}
The determinant constraints in \eqref{A6} are
\begin{equation}
\label{eq:det-UV}
\det U_s=\det V_s=-\frac{s^2}{4},
\end{equation}
which yields
\begin{equation}
\label{eq:det-U-scalar}
p_s^2+q_sr_s=\frac{s^2}{4}.
\end{equation}
Subtracting the two determinant identities in
\eqref{eq:det-UV} gives us
\begin{equation}
\label{eq:linear-residue-constraint}
\left(\frac12+xa_s\right)p_s
+\frac{x}{2}\bigl(\im q_s+b_sr_s\bigr)
=
\frac1{16}
+\frac{x}{4}a_s
+\frac{x^2}{4}\bigl(a_s^2+\im b_s\bigr).
\end{equation}
Substituting \eqref{eq:discrete-Schlesinger} into
\eqref{eq:zeta-Lax-Toda} and comparing the residues at
$\zeta=0$ and $\zeta=-1$ gives
\begin{align}
\label{eq:residue-zero-minus}
V_s\mathcal P_s-\mathcal P_sV_{s-1}
&=-\frac12\mathcal P_s,
\\
\label{eq:residue-zero-plus}
V_{s+1}\mathcal P_{s+1}-\mathcal P_{s+1}V_s
&=-\frac12\mathcal P_{s+1},
\end{align}
and
\begin{align}
\label{eq:residue-beta-minus}
U_s(I-\mathcal P_s)-(I-\mathcal P_s)U_{s-1}
&=-\frac12(I-\mathcal P_s),
\\
\label{eq:residue-beta-plus}
U_{s+1}(I-\mathcal P_{s+1})-(I-\mathcal P_{s+1})U_s
&=-\frac12(I-\mathcal P_{s+1}).
\end{align}
Since both $U_s$ and $V_s$ are traceless, by \eqref{eq:det-UV}, we obtain
\begin{equation}\label{spec-uv}
\operatorname{spec}(U_s)
=
\operatorname{spec}(V_s)
=
\left\{-\frac{s}{2},\frac{s}{2}\right\}.
\end{equation}
Applying Lemma~\ref{lem:rank-one-intertwining} with $n=2$ and $r=1$ to
\eqref{eq:residue-zero-plus}, we have
\begin{equation}
\mathcal P_{s+1}V_s
=
C\mathcal P_{s+1},
\end{equation}
where $C\in\mathbb{C}^{1\times 1}$ is a scalar and
\begin{equation}\label{spec-C}
    C\in \operatorname{spec}(V_s),\ C-\frac12\in \operatorname{spec}(V_{s+1}).
\end{equation}
From \eqref{spec-uv} and \eqref{spec-C}, it follows that $C$ can only be $-s/2$. Similar arguments can be applied to \eqref{eq:residue-zero-minus}, \eqref{eq:residue-beta-minus}-\eqref{eq:residue-beta-plus}. Thus, we obtain
\begin{equation}
\label{eq:eigen-rel-plus}
\mathcal P_{s+1}V_s
=
-\frac{s}{2}\mathcal P_{s+1},
\qquad
(I-\mathcal P_{s+1})U_s
=
-\frac{s}{2}(I-\mathcal P_{s+1}).
\end{equation}
\begin{equation}
\label{eq:eigen-rel-minus}
V_s\mathcal P_s
=
-\frac{s}{2}\mathcal P_s,
\qquad
U_s(I-\mathcal P_s)
=
-\frac{s}{2}(I-\mathcal P_s).
\end{equation}
Taking the $(2,1)$-entries of
\eqref{eq:eigen-rel-plus} and
\eqref{eq:eigen-rel-minus} gives
\begin{align}
\bigl[1-\im\Delta b_{s+1}\bigr]r_s
&=
\im(2p_s+s)\Delta a_{s+1},
\label{eq:entry-plus-1}
\\
\bigl[1+\im\Delta b_{s+1}\bigr]
\left(\frac{\im x}{2}-r_s\right)
&=
-\im\left(
\frac12+xa_s-2p_s+s
\right)\Delta a_{s+1},
\label{eq:entry-plus-2}
\\
\bigl[1-\im\Delta b_s\bigr]
\left(\frac{\im x}{2}-r_s\right)
&=
\im\left(
\frac12+xa_s-2p_s-s
\right)\Delta a_s,
\label{eq:entry-minus-1}
\\
\bigl[1+\im\Delta b_s\bigr]r_s
&=
\im(s-2p_s)\Delta a_s.
\label{eq:entry-minus-2}
\end{align}

\medskip
\noindent\emph{Step 3: A factorization identity.}
Before dividing by the factors occurring in
\eqref{eq:entry-plus-1}--\eqref{eq:entry-minus-2}, we record the
required nonvanishing properties. In any connected domain on which
the functions under consideration are analytic, we claim that 
\begin{equation}
\label{eq:nonvanishing-functions}
r_s\not\equiv0,
\qquad
\frac{\im x}{2}-r_s\not\equiv0,
\qquad
\Delta a_s\not\equiv0,
\qquad
\Delta a_{s+1}\not\equiv0.
\end{equation}
We first recall the last equation in the compatibility condition \eqref{eq:couple-ode-1}, which reads
\begin{equation} \label{eq:compatibility-rs}
   r_s'=2(\im p_s-a_sr_s). 
\end{equation}
If $r_s\equiv0$, then the above equation implies $p_s\equiv0$, contradicting
\eqref{eq:det-U-scalar}. If
$\frac{\im x}{2}-r_s\equiv0$, then
$r_s=\frac{\im x}{2}$ and the above equation again gives
\[
p_s=\frac14+\frac{x}{2}a_s.
\]
It follows from \eqref{eq:Vm} that $\det V_s=0$, contradicting
\eqref{eq:det-UV}. If $\Delta a_{s+1}\equiv0$, then
\eqref{eq:entry-plus-1}--\eqref{eq:entry-plus-2} imply
\[
(1-\im\Delta b_{s+1})r_s=0,
\qquad
(1+\im\Delta b_{s+1})
\left(\frac{\im x}{2}-r_s\right)=0.
\]
Since neither $r_s$ nor $\frac{\im x}{2}-r_s$ is identically zero,
we would obtain simultaneously
\[
1-\im\Delta b_{s+1}\equiv0,
\qquad
1+\im\Delta b_{s+1}\equiv0,
\]
which is impossible. Thus, $\Delta a_{s+1}\not\equiv0$. The proof for
$\Delta a_s\not\equiv0$ is similar. Consequently, we conclude that
\[
\Omega_s:=
\left\{
x:
\Delta a_s(x)\Delta a_{s+1}(x)r_s(x)
\left(\frac{\im x}{2}-r_s(x)\right)\neq0
\right\}
\]
is a nonempty open dense subset of the common domain of analyticity.

Next, we perform the following calculations on $\Omega_s$. Dividing \eqref{eq:entry-plus-1} and
\eqref{eq:entry-plus-2} by the corresponding nonzero factors gives
\[
\frac{1-\im\Delta b_{s+1}}
{2\im\Delta a_{s+1}}
=
\frac{p_s+s/2}{r_s},
\]
and
\[
\frac{1+\im\Delta b_{s+1}}
{2\im\Delta a_{s+1}}
=
-\frac{
\frac14+\frac{x}{2}a_s-p_s+\frac{s}{2}
}{
\frac{\im x}{2}-r_s
}.
\]
Adding these two identities yields
\begin{equation}
\label{eq:gamma-plus-inverse}
\frac{1}{\im\Delta a_{s+1}}
=
\frac{
\frac{\im x}{2}(p_s+s/2)
-r_s(\frac14+\frac{x}{2}a_s+s)
}{
r_s(\frac{\im x}{2}-r_s)
}.
\end{equation}
Likewise, \eqref{eq:entry-minus-1} and
\eqref{eq:entry-minus-2} give
\begin{equation}
\label{eq:gamma-minus-inverse}
\frac{1}{\im\Delta a_s}
=
\frac{
r_s(\frac14+\frac{x}{2}a_s-s)
+\frac{\im x}{2}(\frac{s}{2}-p_s)
}{
r_s(\frac{\im x}{2}-r_s)
}.
\end{equation}
Multiplying \eqref{eq:gamma-plus-inverse} and
\eqref{eq:gamma-minus-inverse}, and using
\eqref{eq:det-U-scalar}, we obtain
\begin{equation}
\label{eq:gamma-product-intermediate}
-\frac{1}{\Delta a_s\Delta a_{s+1}}
=
\frac{1}{
r_s(\frac{\im x}{2}-r_s)^2
}
\bigg[
s^2r_s-\frac{\im xs^2}{2}
-\frac{x^2}{4}q_s
+\frac{\im x}{2}
\left(\frac12+xa_s\right)p_s
-\left(\frac14+\frac{x}{2}a_s\right)^2r_s
\bigg].
\end{equation}
Using \eqref{eq:linear-residue-constraint}, the expression in the above square brackets simplifies to
\[
\left(\frac{\im x}{2}-r_s\right)
\left[
\left(\frac14+\frac{x}{2}a_s\right)^2
+\frac{\im x^2}{4}b_s-s^2
\right].
\]
Hence, we have
\begin{equation}
\label{eq:key-gamma-product}
-\frac{1}{\Delta a_s\Delta a_{s+1}}
=
\frac{
\left(\frac14+\frac{x}{2}a_s\right)^2
+\frac{\im x^2}{4}b_s-s^2
}{
r_s(\frac{\im x}{2}-r_s)
}.
\end{equation}
To simplify the numerator on the RHS of the above identity, we define
\begin{equation}
\label{eq:def-Ym}
Y_s(x)
:=
a_s'(x)
-\frac{a_s(x)}{x}
+\frac{16s^2-1}{4x^2}.
\end{equation}
The first compatibility relation in \eqref{A7} gives $
b_s=\im(a_s'+a_s^2)$, then the numerator becomes
\begin{equation}
\label{eq:ABC-Ym}
\begin{aligned}
\left(\frac14+\frac{x}{2}a_s\right)^2
+\frac{\im x^2}{4}b_s-s^2
&=
\frac1{16}
+\frac{x}{4}a_s
-\frac{x^2}{4}a_s'
-s^2=
-\frac{x^2}{4}Y_s.
\end{aligned}
\end{equation}
Combining \eqref{eq:key-gamma-product} and
\eqref{eq:ABC-Ym}, we obtain
\begin{equation}
\label{eq:Ym-factorization}
Y_s
=
\frac{
4r_s\left(\frac{\im x}{2}-r_s\right)
}{
x^2\Delta a_s\Delta a_{s+1}
}.
\end{equation}

\medskip
\noindent\emph{Step 4: The differential--difference identity.} Taking the $(2,1)$-entry of
\eqref{eq:discrete-compatibility-P} and of the same equation
with $s$ replaced by $s+1$, we obtain, respectively,
\begin{align}
(\Delta a_s)'
&=
-\im\Delta b_s
-(a_s+a_{s-1})\Delta a_s,
\label{eq:gamma-minus-derivative}
\\
(\Delta a_{s+1})'
&=
-\im\Delta b_{s+1}
-(a_{s+1}+a_s)\Delta a_{s+1}.
\label{eq:gamma-plus-derivative}
\end{align}
Furthermore, subtracting the two relations corresponding to
$s\mapsto s+1$, and doing the same for the relations corresponding
to $s-1\mapsto s$, gives
\begin{equation}
\label{eq:rho-gamma-sum}
\frac{\Delta b_{s+1}}{\Delta a_{s+1}}
+
\frac{\Delta b_s}{\Delta a_s}
=
-\frac{2p_s}{r_s}
-
\frac{\frac12+xa_s-2p_s}
{\frac{\im x}{2}-r_s}.
\end{equation}
Taking the logarithmic derivative of
\eqref{eq:Ym-factorization}, we obtain
\begin{equation}
\label{eq:log-Ym-first}
\frac{Y_s'}{Y_s}
=
\frac{r_s'}{r_s}
+
\frac{\frac{\im}{2}-r_s'}
{\frac{\im x}{2}-r_s}
-
\frac{(\Delta a_{s+1})'}{\Delta a_{s+1}}
-
\frac{(\Delta a_s)'}{\Delta a_s}
-\frac2x.
\end{equation}
Using \eqref{eq:gamma-minus-derivative},
\eqref{eq:gamma-plus-derivative}, and
\eqref{eq:rho-gamma-sum}, this becomes
\begin{align}
\frac{Y_s'}{Y_s}
={}&
\frac{r_s'}{r_s}
+
\frac{\frac{\im}{2}-r_s'}
{\frac{\im x}{2}-r_s}
-\im
\left[
\frac{2p_s}{r_s}
+
\frac{\frac12+xa_s-2p_s}
{\frac{\im x}{2}-r_s}
\right]
+a_{s+1}+2a_s+a_{s-1}
-\frac2x.
\label{eq:log-Ym-second}
\end{align}
Recalling \eqref{eq:compatibility-rs}, a direct calculation gives
\begin{equation}
\label{eq:key-cancellation}
\frac{r_s'}{r_s}
+
\frac{\frac{\im}{2}-r_s'}
{\frac{\im x}{2}-r_s}
-\im
\left[
\frac{2p_s}{r_s}
+
\frac{\frac12+xa_s-2p_s}
{\frac{\im x}{2}-r_s}
\right]
=
-4a_s.
\end{equation}
Substituting \eqref{eq:key-cancellation} into
\eqref{eq:log-Ym-second}, we obtain the key
differential--difference identity
\begin{equation}
\label{eq:Ym-log-derivative}
\frac{\d}{\d x}\log Y_s
=
a_{s+1}-2a_s+a_{s-1}-\frac2x.
\end{equation}

\medskip
\noindent\emph{Step 5: Passage to the tau-functions.} Set
\[
z=\frac{x^2}{4},
\qquad
x=2\sqrt z.
\]
By \eqref{e73repeat},
\begin{equation}
\label{eq:v-a-relation}
v(z;s)
=
\frac{x}{2}a_s(x)
+\frac1{16}-s^2-\frac{x^2}{8}.
\end{equation}
Differentiating the above formula with respect to $z$ and using the definition of $Y_s(x)$ in \eqref{eq:def-Ym}, we find
\begin{equation}
\label{eq:Y-v-relation}
z\frac{\d}{\d z}v(z;s)-v(z;s)
=
\frac{x^2}{4}Y_s(x)
=
zY_s(x).
\end{equation}
We recall the definition of $\widehat{\tau}_s(z)$ in \eqref{eq:def-tau-v}. Differentiating \eqref{eq:def-tau-v} with respect to $z$ again and using \eqref{eq:Y-v-relation}, we obtain
\begin{equation}
\label{eq:tau-second-Ym}
\frac{\d^2}{\d z^2}
\log\widehat{\tau}_s(z)
=
\frac{z \frac{\d}{\d z} v(z;s)-v(z;s)}{z^2}
=
\frac{4}{x^2}Y_s(x).
\end{equation}
Taking a logarithmic derivative of the above formula and using
\eqref{eq:Ym-log-derivative} gives us
\begin{equation}
\label{eq:Toda-LHS-log}
\frac{\d}{\d z}
\log\left[
\frac{\d^2}{\d z^2}
\log\widehat{\tau}_s(z)
\right]
=
\left(
a_{s+1}-2a_s+a_{s-1}-\frac4x
\right)\frac{\d x}{\d z}.
\end{equation}
On the other hand, the definition of \eqref{eq:def-tau-v} also implies
\[
\frac{\d}{\d z}
\log
\left[
\frac{
\widehat{\tau}_{s+1}(z)
\widehat{\tau}_{s-1}(z)
}{
\widehat{\tau}_s(z)^2
}
\right]
=
\frac{
v(z;s+1)-2v(z;s)+v(z;s-1)
}{z}.
\]
Using \eqref{eq:v-a-relation}, we have
\[
v(z;s+1)-2v(z;s)+v(z;s-1)
=
\frac{x}{2}
\bigl(a_{s+1}-2a_s+a_{s-1}\bigr)-2.
\]
As $\frac{\d x}{\d z}= \frac{2}{x}$, it follows from the above two formulas that
\begin{equation}
\label{eq:Toda-RHS-log}
\frac{\d}{\d z}
\log
\left[
\frac{
\widehat{\tau}_{s+1}(z)
\widehat{\tau}_{s-1}(z)
}{
\widehat{\tau}_s(z)^2
}
\right]
=
\left(
a_{s+1}-2a_s+a_{s-1}-\frac4x
\right)\frac{\d x}{\d z}.
\end{equation}
Comparing \eqref{eq:Toda-LHS-log} and
\eqref{eq:Toda-RHS-log}, we conclude that there exists a nonzero
constant $C_s$, independent of $z$, such that
\begin{equation}
\label{eq:Toda-with-Cm}
\frac{\d^2}{\d z^2}
\log\widehat{\tau}_s(z)
=
C_s
\frac{
\widehat{\tau}_{s+1}(z)
\widehat{\tau}_{s-1}(z)
}{
\widehat{\tau}_s(z)^2
},
\qquad s>\frac12.
\end{equation}
\medskip
\noindent\emph{Step 6: Normalization.}
The comparison of logarithmic derivatives in the previous step
determines the Toda relation only up to a nonzero constant independent
of $z$, that is equation (\ref{eq:Toda-with-Cm}).
We now use the multiplicative normalization freedom of
$\widehat{\tau}_s$. Fix
\[
s_0\in\left(-\frac12,\frac12\right],
\qquad
s_n=s_0+n,
\qquad n\geq0.
\]
For each $n$, the tau-function $\widehat{\tau}_{s_n}$ is determined
only up to multiplication by a nonzero constant. Thus we may replace
\[
\widehat{\tau}_{s_n}(z)
\longmapsto
\widetilde{\tau}_{s_{n}}:=\kappa_n\widehat{\tau}_{s_n}(z),
\qquad
\kappa_n\neq0.
\]
Under this rescaling,
\[
\frac{\d^2}{\d z^2}
\log\widetilde{\tau}_{s_{n}}
=
\frac{\d^2}{\d z^2}
\log\widehat{\tau}_{s_n}(z),
\]
whereas
\[
\frac{
\widetilde{\tau}_{s_{n+1}}
\widetilde{\tau}_{s_{n-1}}
}{
\bigl(\widetilde{\tau}_{s_{n}})^2
}
=
\frac{\kappa_{n+1}\kappa_{n-1}}{\kappa_n^2}
\frac{
\widehat{\tau}_{s_{n+1}}(z)
\widehat{\tau}_{s_{n-1}}(z)
}{
\widehat{\tau}_{s_n}(z)^2
}.
\]
Consequently, the coefficient $C_{s_n}$ in
\eqref{eq:Toda-with-Cm} is transformed into
\[
C_{s_n}
\frac{\kappa_n^2}
{\kappa_{n+1}\kappa_{n-1}}.
\]
Choose $\kappa_0,\kappa_1\neq0$ arbitrarily and define recursively
\[
\kappa_{n+1}
=
C_{s_n}\frac{\kappa_n^2}{\kappa_{n-1}},
\qquad n\geq1.
\]
Then
\[
C_{s_n}
\frac{\kappa_n^2}
{\kappa_{n+1}\kappa_{n-1}}
=1,
\qquad n\geq1.
\]
Since $s_1=s_0+1>\frac12$, relation
\eqref{eq:Toda-with-Cm} applies to every $s_n$ with $n\geq1$.
Therefore, after this normalization,
\[
\frac{\d^2}{\d z^2}
\log\widehat{\tau}_{s_n}(z)
=
\frac{
\widehat{\tau}_{s_{n+1}}(z)
\widehat{\tau}_{s_{n-1}}(z)
}{
\widehat{\tau}_{s_n}(z)^2
},
\qquad n\geq1.
\]
This is precisely \eqref{eq:intro-toda}.

All identities involving divisions or logarithmic derivatives are
first established on the open dense set on which the corresponding
factors do not vanish. After clearing denominators, they extend to
the full common domain of meromorphicity by analytic continuation.

This completes the proof of the theorem.
\end{proof}

\section{The Bertola--Mo isomonodromic tau-function}
\label{sec:BM-tau-function}

In this section, we relate the tau-function $\widehat{\tau}_s$ introduced in \eqref{eq:def-tau-v} to the isomonodromic tau-function defined by Bertola and Mo via spectral-curve residues \cite[Section~6, Theorem~6.3]{BertolaMo2005}, thereby proving Proposition~\ref{repforjmutau}. We first verify the local spectral data of the Lax connection at infinity and determine the asymptotic expansion of its spectral curve. We then pass from the full asymptotic expansion of the Riemann--Hilbert solution to a normalized formal solution at infinity, match the $x$-deformation with the normalized isomonodromic deformation of \cite{BertolaMo2005}, and evaluate the resulting residue formula.

Fix $s>-\tfrac12$. We recall the Lax pair associated with RHP~\ref{PIIImodel} in \eqref{eq:x-Lax-Qm} and \eqref{eq:zeta-Lax-Toda}:
\begin{equation}
\label{eq:BM-Lax-pair}
\frac{\partial Q_s}{\partial\zeta}
=A_s(\zeta;x)Q_s,
\qquad
\frac{\partial Q_s}{\partial x}
=(\zeta G_\infty+G_s)Q_s,
\end{equation}
where
\[
A_s(\zeta;x):=xF_\infty+\frac{V_s}{\zeta}+\frac{U_s}{\zeta+1}
\]
with $U_s$ and $V_s$ given by \eqref{eq:Um}--\eqref{eq:Vm} and satisfying $\det U_s=\det V_s=-\frac{s^2}{4}$. Note that the solution to RHP~\ref{PIIImodel} is unimodular, that is, $\det Q_s(\zeta)\equiv1$ for $x>0$.

Fix $x_0>0$. By Proposition~\ref{Fredana} and Remark~\ref{mero}, we may choose a small disk $D\subset\{\operatorname{Re}x>0\}$ centered at $x_0$ such that $Q_s(\zeta)$ depends holomorphically on $x\in D$. Since $\det Q_s(\zeta)\equiv1$ for $x\in D$, the inverse $Q_s(\zeta)^{-1}$ is also holomorphic in $x\in D$ for each fixed $\zeta\in\mathbb C\setminus\Sigma_Q$. We can rewrite \eqref{eq:BM-Lax-pair} as
\[
\frac{\partial Q_s}{\partial\zeta}Q_s^{-1}-xF_\infty
=\frac{V_s}{\zeta}+\frac{U_s}{\zeta+1},
\qquad
\frac{\partial Q_s}{\partial x}Q_s^{-1}-\zeta G_\infty=G_s
\]
for any $\zeta\in\mathbb C\setminus\overline{\Sigma_Q}$. This shows that $U_s$, $V_s$, and $G_s$ are holomorphic for $x\in D$.

Since $xF_\infty=\frac{\im x}{2}\sigma_+\ne0$ on $D$, the connection $A_s(\zeta;x)\,\d\zeta$ has an irregular singularity of Poincar\'e rank one at $\zeta=\infty$, while its finite singularities are fixed Fuchsian poles. For $s\ne0$, the relation $\det U_s=\det V_s=-s^2/4\ne0$ ensures that both $\zeta=0$ and $\zeta=-1$ are poles on $D$. For $s=0$, it follows from \eqref{eq:prop2.5-F0F1} that $U_0=0$ and $(V_0)_{21}=\im x/2\ne0$, so $\zeta=-1$ is removable and $\zeta=0$ is the only finite pole.

To apply \cite{BertolaMo2005} to $A_s$, we first recall the corresponding local conditions at infinity. Consider a $2\times2$ rational connection $\partial_\zeta-A(\zeta)$ with an irregular singularity of Poincar\'e rank one at $\zeta=\infty$. Suppose that, for some $\zeta$-independent invertible matrix $S$,
\[
S^{-1}A(\zeta)S
=
\begin{pmatrix}
0&1\\
0&0
\end{pmatrix}
+\frac{M_1}{\zeta}+O(\zeta^{-2}),
\qquad \zeta\to\infty.
\]
In this single-block case, the genericity condition of \cite[Definition~2.1]{BertolaMo2005} reduces to
\begin{equation}
\label{eq:BM-nondegeneracy}
(M_1)_{21}\neq 0.
\end{equation}
By \cite[Proposition~3.8, Eq.~(3.40)]{BertolaMo2005}, the corresponding bare solution for $n=2$ and $r=1$ is
\begin{equation}
\label{eq:BM-general-bare}
\Psi^{\mathrm{bare}}(\zeta)
=
\exp\!\left(
t_1^\infty\mathcal H(\zeta)
+\frac{t_2^\infty}{2}\mathcal H(\zeta)^2
\right)
\zeta^{(t_0^\infty I-G)/2},
\end{equation}
where
\begin{equation}
\label{defofmathcalH}
\mathcal H(\zeta)=
\begin{pmatrix}
0&\zeta\\
1&0
\end{pmatrix},
\qquad
G=
\begin{pmatrix}
0&0\\
0&1
\end{pmatrix},
\end{equation}
and $t_0^\infty,t_1^\infty,t_2^\infty$ are scalar parameters. In the next lemma, we verify these hypotheses of \cite{BertolaMo2005} for $A_s(\zeta;x)$ and determine the asymptotic expansion of its spectral curve at infinity.

\begin{lem}
\label{lem:BM-spectral-data}
Fix $s>-\frac12$ and let $D$ be the complex neighborhood of $x_0>0$ chosen above.
\begin{enumerate}
\item[\textup{(1)}] Condition \eqref{eq:BM-nondegeneracy} holds for every $x\in D$. Moreover, the factor
\begin{equation} \label{eq:phi-infty}
    \Phi^\infty(\zeta;x):= \zeta^{\frac{1}{4}\sigma_3}\frac{1}{\sqrt{2}}\begin{bmatrix}1&1\\ -1&1\end{bmatrix}\e^{-\im\frac{\pi}{4}\sigma_3}\e^{-\im\varpi(\zeta;x)\sigma_3},
\end{equation}
appearing in the RHP normalization \eqref{A4} satisfies $\Phi^\infty=\Psi^{\mathrm{bare}}C$ for a constant invertible matrix $C$, where $\Psi^{\mathrm{bare}}$ is given by \eqref{eq:BM-general-bare} with
\begin{equation}
\label{eq:BM-bare-times}
t_0^\infty=\frac12,
\qquad
t_1^\infty=\im x,
\qquad
t_2^\infty=0.
\end{equation}
\item[\textup{(2)}] The spectral curve $\det\bigl(yI-A_s(\zeta;x)\bigr)=0$ satisfies the asymptotic expansion
\begin{equation}
\label{eq:BM-spectral-expansion}
y^2=-\frac{x^2}{4\zeta}+\left(\frac1{16}+\frac{x}{2}a_s\right)\frac1{\zeta^2}+O(\zeta^{-3}),
\qquad \zeta\to\infty.
\end{equation}
\end{enumerate}
\end{lem}

\begin{proof}
(1) Expanding $A_s(\zeta;x)$ as $\zeta\to\infty$ gives
\[
A_s(\zeta;x)=\frac{\im x}{2}\sigma_++\frac{U_s+V_s}{\zeta}-\frac{U_s}{\zeta^{2}}+O(\zeta^{-3}).
\]
With $S=\operatorname{diag}(\im x/2,1)$ and $U_s+V_s=\frac14\sigma_3+\frac{x}{2}G_s$, we obtain $S^{-1}(xF_\infty)S=\sigma_+$ and
\[
(M_1)_{21}=\bigl(S^{-1}(U_s+V_s)S\bigr)_{21}=-\frac{x^2}{4}\ne0,
\]
for all $x\in D$, which verifies \eqref{eq:BM-nondegeneracy}. Next,
we express the factor $\Phi^\infty$ in \eqref{eq:phi-infty} as 
\begin{equation}
\label{eq:BM-Phi}
\Phi^\infty(\zeta;x)=\zeta^{\frac14\sigma_3}C\e^{-\im x\zeta^{1/2}\sigma_3},
\qquad
C=\frac1{\sqrt2}
\begin{pmatrix}
1&1\\
-1&1
\end{pmatrix}
\e^{-\frac{\im\pi}{4}\sigma_3},
\end{equation}
A direct computation gives
\[
C\sigma_3C^{-1}
=
-\begin{pmatrix}
0&1\\
1&0
\end{pmatrix},
\]
and hence $\mathcal H(\zeta)\zeta^{\frac14\sigma_3}C=-\zeta^{1/2}\zeta^{\frac14\sigma_3}C\sigma_3$. Consequently,
\begin{equation}
\label{eq:BM-Phi-bare-identity}
\Phi^\infty(\zeta;x)=\Psi^{\mathrm{bare}}(\zeta;x)C,
\qquad
\Psi^{\mathrm{bare}}(\zeta;x):=\e^{\im x\mathcal H(\zeta)}\zeta^{\frac14\sigma_3}.
\end{equation}
Comparing $\Psi^{\mathrm{bare}}(\zeta;x)$ with \eqref{eq:BM-general-bare} yields \eqref{eq:BM-bare-times}. Moreover,
\[
xF_\infty=\frac12
\begin{pmatrix}
t_2^\infty&t_1^\infty\\
0&t_2^\infty
\end{pmatrix},
\qquad
(U_s+V_s)_{21}=\frac12 t_1^\infty,
\]
which matches the canonical form of \cite[Eqs.~(3.18) and (3.51)]{BertolaMo2005} for $n=2$ and $r=1$.

(2) Since $A_s(\zeta;x)$ is traceless and $F_\infty^2=0$, expanding $y^2=\frac12\operatorname{Tr}\bigl(A_s(\zeta;x)^2\bigr)$ as $\zeta\to\infty$ gives
\[
y^2
=\frac{\operatorname{Tr}\bigl(xF_\infty(U_s+V_s)\bigr)}{\zeta}
+\frac{\frac12\operatorname{Tr}\bigl((U_s+V_s)^2\bigr)-\operatorname{Tr}(xF_\infty U_s)}{\zeta^2}
+O(\zeta^{-3}).
\]
Using $xF_\infty=\frac{\im x}{2}\sigma_+$, $U_s+V_s=\frac14\sigma_3+\frac{x}{2}G_s$, and $(U_s)_{21}=r_s$, we find $\operatorname{Tr}\bigl(xF_\infty(U_s+V_s)\bigr)=-\frac{x^2}{4}$ and
\[
\frac12\operatorname{Tr}\bigl((U_s+V_s)^2\bigr)-\operatorname{Tr}(xF_\infty U_s)
=\left(\frac14+\frac{x}{2}a_s\right)^2+\frac{\im x^2}{4}b_s-\frac{\im x}{2}r_s.
\]
By Proposition~\ref{recallprop25}, we have $\im b_s=-(a_s^2+a_s')$ and $-\im r_s=\frac12(xa_s)'=\frac12(a_s+xa_s')$ on $D$. Substituting these identities cancels both $a_s^2$ and $a_s'$, yielding \eqref{eq:BM-spectral-expansion}.

This finishes the proof of the lemma.
\end{proof}

We are now ready to prove Proposition~\ref{repforjmutau} and establish the connection with Bertola--Mo isomonodromic $\tau$-functions.

\begin{proof}[Proof of Proposition~\ref{repforjmutau}]
Fix $x_0>0$ and let $D\subset\{\operatorname{Re}x>0\}$ be as above. For each $x\in D$, define $M(\zeta):=Q_s(\zeta)\bigl(\Phi^\infty(\zeta;x)\bigr)^{-1}$ on an open sector $\mathcal S_0\subset\mathbb C\setminus\Sigma_Q$ on which $M$ is holomorphic and admits the full asymptotic expansion
\begin{equation}
\label{eq:BM-full-asymp}
M(\zeta)\sim Y^\infty(\zeta):=I+\sum_{k=1}^\infty Q_k(x,s)\zeta^{-k},
\qquad \zeta\to\infty,
\end{equation}
where $Q_1(x,s)$ coincides with the coefficient in \eqref{A4}.\footnote{Although only the first three terms are provided in \eqref{A4} together with an error estimate, the full asymptotic expansion above can be obtained with additional effort.}

Because $M$ is holomorphic on $\mathcal S_0$, the asymptotic expansion \eqref{eq:BM-full-asymp} may be differentiated term-by-term on any closed subsector $\mathcal S\subset\mathcal S_0$, yielding $\partial_\zeta M(\zeta)\sim\partial_\zeta Y^\infty(\zeta)$ as $\zeta\to\infty$ in $\mathcal S$. By \eqref{eq:BM-Lax-pair} and \eqref{eq:BM-Phi-bare-identity}, the matrix $M=(Q_s C^{-1})(\Psi^{\mathrm{bare}})^{-1}$ satisfies
\begin{equation}
\partial_\zeta M=A_s M-M D^\infty,
\qquad
D^\infty(\zeta):=(\partial_\zeta\Psi^{\mathrm{bare}})(\Psi^{\mathrm{bare}})^{-1}.
\end{equation}
Comparing asymptotic expansions on $\mathcal S$ gives the formal differential equation $\partial_\zeta Y^\infty=A_s Y^\infty-Y^\infty D^\infty$. Consequently, $Y^\infty\Psi^{\mathrm{bare}}$ is a formal solution of $\partial_\zeta\Psi=A_s\Psi$ at infinity with $Y_0^\infty\equiv I$ and $Y_1^\infty=Q_1(x,s)$ on $D$. In particular, $\d Y_0^\infty=0$.

Along the $x$-deformation, all finite poles of $A_s(\zeta;x)\,\d\zeta$ are fixed and Fuchsian, so neither finite irregular singularities nor pole-motion terms contribute. Moreover, $\d Y_0^\infty=0$, and Lemma~\ref{lem:BM-spectral-data}\textup{(1)} gives $\d t_0^\infty=\d t_2^\infty=0$ and $\d t_1^\infty=\im\,\d x$. By \cite[Proposition~3.8, Eq.~(3.39)]{BertolaMo2005}, the bare deformation $1$-form at infinity reduces to $\mathcal T^{\infty,\mathrm{bare}}=\mathcal H(\zeta)\,\d t_1^\infty=\im\mathcal H(\zeta)\,\d x$. The normalized deformation $1$-form $T_{\mathrm{BM}}$ of \cite[Theorem~5.5, Eq.~(5.31), and Corollary~5.7]{BertolaMo2005} therefore reduces to
\begin{align*}
T_{\mathrm{BM}}
&=\bigl(Y^\infty\mathcal T^{\infty,\mathrm{bare}}(Y^\infty)^{-1}\bigr)_+
 =\bigl(Y^\infty\im\mathcal H(\zeta)(Y^\infty)^{-1}\bigr)_+\,\d x\\
&=\bigl(\im\zeta\sigma_++\im\sigma_-+\im[Q_1,\sigma_+]\bigr)\,\d x
 =(\zeta G_\infty+G_s)\,\d x,
\end{align*}
where $(\cdot)_+$ denotes the polynomial part at infinity and the last equality follows from Proposition~\ref{recallprop25}. Since Proposition~\ref{recallprop25} guarantees the zero-curvature compatibility $[\partial_\zeta-A_s,\partial_x-(\zeta G_\infty+G_s)]=0$, the Lax system \eqref{eq:BM-Lax-pair} is the restriction of the normalized integrable Pfaffian system of \cite[Corollary~5.7]{BertolaMo2005} to the $x$-slice. In particular, the generalized monodromy data of \cite[Definition~5.3]{BertolaMo2005} are preserved on $D$ by \cite[Theorem~5.5]{BertolaMo2005}.

To evaluate the Bertola--Mo $\tau$-function, let $\Sigma$ be the compact Riemann surface obtained by compactifying and normalizing the spectral curve $\det\bigl(yI-A_s(\zeta;x)\bigr)=0$, equipped with the two-sheeted branched covering $\pi:\Sigma\to\mathbb{CP}^1$ sending $(\zeta,y)$ to $\zeta$. Since the leading coefficient $-x^2/4$ of $\zeta^{-1}$ in \eqref{eq:BM-spectral-expansion} is nonzero on $D$, the covering $\pi$ has a branch point of order $2$ at $\zeta=\infty$, so that $\pi^{-1}(\infty)$ consists of a single point $P_\infty\in\Sigma$. Because $\zeta=\infty$ is the only irregular singularity, all finite poles are fixed, and $\d t_2^\infty=0$, \cite[Theorem~6.3, Eq.~(6.24)]{BertolaMo2005} reduces to
\begin{equation}
\d\log\tau_s^{\mathrm{BM}}
=\operatorname*{res}_{P_\infty}\bigl(\zeta^{1/2}y\,\d\zeta\bigr)\,\d t_1^\infty.
\end{equation}
Near $P_\infty$, introduce a local holomorphic coordinate $\lambda$ vanishing at $P_\infty$ such that $\zeta=\lambda^{-2}$ and $\zeta^{1/2}=\lambda^{-1}$, with the sign of $\lambda$ chosen so that $y$ has leading term $\frac{\im x}{2}\lambda$, matching $t_1^\infty=\im x$. Taking the square root of \eqref{eq:BM-spectral-expansion} gives
\begin{equation}
y=\frac{\im x}{2}\lambda
  +\frac{1}{\im x}\left(\frac1{16}+\frac{x}{2}a_s\right)\lambda^3
  +O(\lambda^5).
\end{equation}
Since $\zeta^{1/2}\,\d\zeta=-2\lambda^{-4}\,\d\lambda$, we obtain
\begin{equation}
\zeta^{1/2}y\,\d\zeta
=\left[-\im x\lambda^{-3}
  -\frac{2}{\im x}\left(\frac1{16}+\frac{x}{2}a_s\right)\lambda^{-1}
  +O(\lambda)\right]\d\lambda.
\end{equation}
Multiplying the residue at $\lambda=0$ by $\d t_1^\infty=\im\,\d x$ yields
\begin{equation}
\frac{\d}{\d x}\log\tau_s^{\mathrm{BM}}(x)
=-\frac{2}{x}\left(\frac1{16}+\frac{x}{2}a_s\right)
=-a(x,s)-\frac1{8x},
\end{equation}
on $D$. Since $x_0>0$ was arbitrary, this proves \eqref{eq:BM-tau-derivative} for all $x>0$.

Finally, set $x=2\sqrt{z}$. By \eqref{eq:def-tau-v}, \eqref{e73repeat}, and \eqref{ab}, we have
\begin{equation}
z\frac{\d}{\d z}\log\widehat\tau_s(z)
=v(z;s)+\frac{z}{2}
=\frac{x}{2}a(x,s)+\frac1{16}-s^2.
\end{equation}
On the other hand, $z\,\d/\d z=(x/2)\,\d/\d x$, so \eqref{eq:BM-tau-derivative} gives
\begin{equation}
z\frac{\d}{\d z}\log\tau_s^{\mathrm{BM}}(2\sqrt{z})
=-\frac{x}{2}a(x,s)-\frac1{16}.
\end{equation}
Consequently,
\begin{equation}
z\frac{\d}{\d z}\log\!\bigl(\widehat\tau_s(z)\tau_s^{\mathrm{BM}}(2\sqrt{z})\bigr)=-s^2.
\end{equation}
Since $a(x,s)$ is analytic for $x>0$, equation \eqref{eq:BM-tau-derivative} continues $\tau_s^{\mathrm{BM}}$ from any nonzero initial value along this interval. The product $z^{s^2}\widehat\tau_s(z)\tau_s^{\mathrm{BM}}(2\sqrt{z})$ is therefore a nonzero constant on $z>0$. Absorbing the power of $2$ into the constant $C_s$ gives
\begin{equation}
\widehat\tau_s(z)
=C_s(2\sqrt{z})^{-2s^2}\bigl[\tau_s^{\mathrm{BM}}(2\sqrt{z})\bigr]^{-1},
\qquad C_s\ne0,
\end{equation}
which is \eqref{eq:widehat-tau-BM-relation}. This completes the proof of the proposition.
\end{proof}

\section{A determinantal representation for $\widehat{\tau}_m(z)$}
\label{sec:Bessel-determinant}

In this section, we specialize Theorem~\ref{thm:intro-toda}
to the integer orbit $s=m\in\mathbb Z_{\geq0}$.
Starting from the explicit Bessel solution of
RHP~\ref{PIIImodel} at $m=0$, we determine the first
nontrivial member of the integer sequence by means of
the Schlesinger transformation $0\mapsto1$.
The Toda lattice equation then yields a determinantal
representation for the entire integer sequence. Throughout this section, we use the change of variables
\[
z=\frac{x^2}{4},
\qquad
x=2\sqrt z.
\]
Here and throughout this section, logarithmic
derivatives of nonvanishing functions are
understood as ratios of derivatives to the
corresponding functions.
Recall from \eqref{ab} that
\[
a(x,s)=-\im Q_1^{21}(x,s).
\]
It follows directly from \eqref{eq:def-tau-v}
and \eqref{e73repeat} that
\begin{equation}
\label{def:tau_m}
z\frac{\d}{\d z}\log\widehat{\tau}_s(z)
=
\sqrt z\,a(2\sqrt z,s)
+\frac{1}{16}-s^2,
\qquad z>0.
\end{equation}

\subsection{The initial data for the integer Toda sequence}
\label{subsec:integer-initial-data}

We first determine explicitly the functions
$a(x,0)$ and $a(x,1)$, which provide the initial
data for the integer Toda sequence.

\begin{lem}[The initial Bessel solutions]
\label{lem:initial-Bessel-solutions}
For $x>0$, we have
\begin{equation}
\label{eq:a0-Bessel}
a(x,0)=-\frac{1}{8x},
\end{equation}
and
\begin{equation}
\label{eq:a1-Bessel}
a(x,1)
=
\frac{I_0(x)}{I_1(x)}
-\frac{1}{8x}
=
\frac{I_1'(x)}{I_1(x)}
+\frac{7}{8x},
\end{equation}
where $I_\nu$ denotes the modified Bessel
function of the first kind of order $\nu$.
\end{lem}

\begin{proof}
By \cite[Remark~C.3]{BothnerWei2026PainleveCUE},
the unique solution of RHP~\ref{PIIImodel}
for $s=0$ is given by
\begin{equation}
\label{eq:Q0-explicit-Bessel}
Q(\zeta;x,0)
=
x^{-\frac12\sigma_3}
\e^{\frac{\im\pi}{4}\sigma_3}
J(x^2\zeta;0),
\end{equation}
where $J(\cdot;0)$ is the Bessel model function
defined in
\cite[Appendix~C, Eq.~(C.1)]{BothnerWei2026PainleveCUE}.
In particular, we have $Q_1^{21}(x,0)
=
-\frac{\im}{8x}$. It then follows from \eqref{ab} that
\[
a(x,0)
=
-\im Q_1^{21}(x,0)
=
-\frac{1}{8x},
\]
which proves \eqref{eq:a0-Bessel}. 

We next determine $a(x,1)$ by using the first
Schlesinger transformation. By Lemma~\ref{lem:Schlesinger_general},
\begin{equation}
\label{eq:first-Schlesinger-Bessel}
\sqrt{\zeta(\zeta+1)}\,Q(\zeta;x,1)
=
(\zeta I+\mathcal P_1)Q(\zeta;x,0),
\end{equation}
where
\begin{equation}
\label{eq:P1-Bessel}
\mathcal P_1
=
\frac12 I+Q_1(x,1)-Q_1(x,0)
\end{equation}
is a rank-one projector. Let
\[
\mathbf e_1=
\begin{pmatrix}
1\\0
\end{pmatrix}.
\]
The local behavior \eqref{A1} of $Q(\zeta;x,1)$
at $\zeta=-1$ gives
\[
Q(\zeta;x,1)\mathbf e_1
=
O(|\zeta+1|^{1/2}),
\qquad \zeta\to-1.
\]
As $Q(\zeta;x,0)$ is analytic at $\zeta=-1$, it therefore follows from
\eqref{eq:first-Schlesinger-Bessel} that
\[
(\mathcal P_1-I)
Q(-1;x,0)\mathbf e_1= \mathbf 0.
\]
This gives us 
\begin{equation}
\label{eq:P1-v}
\mathcal P_1\mathbf v=\mathbf v,
\end{equation}
with $\mathbf v
:=
Q(-1;x,0)\mathbf e_1$.

Similarly, we consider the local behavior at
$\zeta=0$ within the sector $\Omega_4$. Recalling \eqref{eq:Q-zeta-0}, one can see 
\[
\mathcal M_4(\zeta)\mathbf e_1=\mathbf e_1, \qquad s = 0,1.
\]
Then, we have from the local representation \eqref{A2} that
\[
Q(\zeta;x,s)\mathbf e_1
=
\zeta^{s/2}\widecheck Q(\zeta;x,s)\mathbf e_1,
\qquad s=0,1,
\]
where $\widecheck Q(\zeta;x,s)$ is analytic at $\zeta = 0$ and non-vanishing. Combining the above formula with \eqref{eq:first-Schlesinger-Bessel}, we have 
\begin{equation}
\label{eq:P1-u}
\mathcal P_1\mathbf u= \mathbf 0,
\end{equation}
with $\mathbf u
:=\widecheck Q(0;x,0)\mathbf e_1$.

We now calculate the vectors $\mathbf u$ and
$\mathbf v$ in \eqref{eq:P1-v} and \eqref{eq:P1-u} explicitly. By \eqref{eq:Q0-explicit-Bessel} and the definition
of the Bessel model function in
\cite[Appendix~C, Eq.~(C.1)]{BothnerWei2026PainleveCUE},
for $r>0$ we have 
\begin{equation}
\label{eq:Q0-first-column-Bessel}
Q(-r;x,0)\mathbf e_1
=
\sqrt{\pi}
\begin{pmatrix}
\displaystyle
\frac{3}{8\sqrt x}I_0(x\sqrt r)
+
\sqrt{xr}\,I_0'(x\sqrt r)
\\[2mm]
\displaystyle
\im\sqrt x\,I_0(x\sqrt r)
\end{pmatrix}.
\end{equation}
Using
\[
I_0(0)=1,
\qquad
I_0'(t)=I_1(t),
\qquad
I_1(0)=0,
\]
and taking $r\to0^+$ in
\eqref{eq:Q0-first-column-Bessel}, we obtain
\begin{equation}
\label{eq:u-explicit-Bessel}
\mathbf u
=
\sqrt{\pi}
\begin{pmatrix}
\displaystyle\frac{3}{8\sqrt x}\\[2mm]
\im\sqrt x
\end{pmatrix}.
\end{equation}
On the other hand, taking $r=1$ in \eqref{eq:Q0-first-column-Bessel}, we get
\begin{equation}
\label{eq:v-explicit-Bessel}
\mathbf v
=
\sqrt{\pi}
\begin{pmatrix}
\displaystyle
\frac{3}{8\sqrt x}I_0(x)
+\sqrt x\,I_1(x)
\\[2mm]
\im\sqrt x\,I_0(x)
\end{pmatrix}.
\end{equation}
In particular, the above two formulas give us
\begin{equation}
\label{eq:v-u-relation}
\mathbf v
=
I_0(x)\mathbf u
+
\sqrt{\pi x}\,I_1(x)\mathbf e_1.
\end{equation}
Since $I_1(x)>0$ for $x>0$, the vectors
$\mathbf u$ and $\mathbf v$ are linearly
independent.

Now, we are ready to compute $a(x,1)$ explicitly. To see it, we left multiply $\mathcal P_1$ to both sides of
\eqref{eq:v-u-relation}. With \eqref{eq:P1-v} and \eqref{eq:P1-u}, we obtain
\[
\mathbf v
=
\sqrt{\pi x}\,I_1(x)\mathcal P_1\mathbf e_1.
\]
Taking the second component in the above formula and using
\eqref{eq:v-explicit-Bessel}, we arrive at
\begin{equation}
\label{eq:P1-21-Bessel}
(\mathcal P_1)_{21}
=
\im\frac{I_0(x)}{I_1(x)}.
\end{equation}
On the other hand, by \eqref{eq:P1-Bessel},
\[
(\mathcal P_1)_{21}
=
Q_1^{21}(x,1)-Q_1^{21}(x,0).
\]
Recalling the relation in \eqref{ab} that $Q_1^{21}(x,s)=\im a(x,s)$, we have from the above two formulas
\[
a(x,1)-a(x,0)
=
\frac{I_0(x)}{I_1(x)}.
\]
By \eqref{eq:a0-Bessel}, it follows that
\[
a(x,1)
=
\frac{I_0(x)}{I_1(x)}
-\frac{1}{8x}.
\]
Finally, with the recurrence relation of the Bessel functions 
$I_1'(x)=I_0(x)-\frac{1}{x}I_1(x)$, we obtain \eqref{eq:a1-Bessel}. This completes the proof of the lemma.
\end{proof}

The preceding lemma immediately determines the first two
tau-functions in the integer Toda sequence.

\begin{lem}[The initial tau-functions]
\label{lem:initial-tau-functions}
The tau-functions $\widehat{\tau}_0(z)$ and
$\widehat{\tau}_1(z)$ defined by \eqref{eq:def-tau-v}
can be normalized so that
\begin{equation}
\label{eq:initial-tau-functions}
\widehat{\tau}_0(z)=1,
\qquad
\widehat{\tau}_1(z)=z^{-1/2}I_1(2\sqrt z),
\qquad z>0.
\end{equation}
\end{lem}

\begin{proof}
By \eqref{def:tau_m} and
Lemma~\ref{lem:initial-Bessel-solutions}, we have
\[
z\frac{\d}{\d z}\log\widehat{\tau}_0(z)
=
\sqrt z\,a(2\sqrt z,0)+\frac{1}{16}
=0,
\]
and
\begin{align*}
z\frac{\d}{\d z}\log\widehat{\tau}_1(z)
&=
\left.
\frac{x}{2}
\left(
\frac{\d}{\d x}\log I_1(x)+\frac{7}{8x}
\right)
\right|_{x=2\sqrt z}
+\frac{1}{16}-1\\
&=
z\frac{\d}{\d z}
\log\left(z^{-1/2}I_1(2\sqrt z)\right).
\end{align*}
Integrating these identities and choosing the
multiplicative constants appropriately yields
\eqref{eq:initial-tau-functions}.
\end{proof}

\subsection{Proof of Corollary~\ref{cor:intro-bessel}}

\begin{proof}[Proof of Corollary~\ref{cor:intro-bessel}]
By Theorem~\ref{thm:intro-toda}, applied to the
integer orbit with $s_0=0$, the tau-functions
can be normalized so that
\begin{equation}
\label{eq:integer-Toda}
\frac{\d^2}{\d z^2}\log\widehat{\tau}_m(z)
=
\frac{
\widehat{\tau}_{m+1}(z)\widehat{\tau}_{m-1}(z)
}{
\widehat{\tau}_m(z)^2
},
\qquad m\geq1.
\end{equation}
Since \eqref{eq:integer-Toda} is invariant under
the transformation
\[
\widehat{\tau}_m(z)
\longmapsto
A^{1-m}B^m\widehat{\tau}_m(z),
\qquad A,B\in\mathbb C\setminus\{0\},
\]
we may impose the initial conditions
\eqref{eq:initial-tau-functions}. Moreover, by \eqref{eq:def-tau-v},
\[
\widehat{\tau}_m(z)
=
\widehat{\tau}_m(z_0)
\exp\left\{
\int_{z_0}^{z}
\left(\frac{v(u;m)}{u}+\frac12\right)\d u
\right\},
\qquad z,z_0>0.
\]
Since $v(\cdot;m)$ is analytic on $(0,\infty)$
and $\widehat{\tau}_m(z_0)\neq0$, each
$\widehat{\tau}_m$ is nonvanishing on $(0,\infty)$.
Consequently, the bilinear form of
\eqref{eq:integer-Toda},
\begin{equation}
\label{eq:integer-Toda-bilinear}
\widehat{\tau}_m\widehat{\tau}_m''
-
(\widehat{\tau}_m')^2
=
\widehat{\tau}_{m+1}\widehat{\tau}_{m-1},
\qquad m\geq1,
\end{equation}
uniquely determines the entire sequence from
its first two members. Let
\[
\phi(z):=z^{-1/2}I_1(2\sqrt z)
\]
and define the Hankel determinants
\begin{equation}
\label{eq:Hankel-Delta}
\Delta_m(z)
:=
\det\left[\phi^{(j+k)}(z)\right]_{j,k=0}^{m-1},
\qquad m\geq1,
\end{equation}
with $\Delta_0(z):=1$. By the Desnanot--Jacobi
identity, these determinants satisfy
\begin{equation}
\label{eq:Hankel-Toda-bilinear}
\Delta_m\Delta_m''-(\Delta_m')^2
=
\Delta_{m+1}\Delta_{m-1},
\qquad m\geq1.
\end{equation}
Since
\[
\Delta_0(z)=\widehat{\tau}_0(z),
\qquad
\Delta_1(z)=\widehat{\tau}_1(z),
\]
comparison of \eqref{eq:integer-Toda-bilinear}
and \eqref{eq:Hankel-Toda-bilinear}, together
with the nonvanishing of $\widehat{\tau}_m$,
gives by induction
\begin{equation}
\label{eq:tau-Delta-equality}
\widehat{\tau}_m(z)=\Delta_m(z),
\qquad m\geq0.
\end{equation}
Using the standard Bessel differentiation identity
\[
\frac{\d}{\d z}
\left(z^{-\nu/2}I_\nu(2\sqrt z)\right)
=
z^{-(\nu+1)/2}I_{\nu+1}(2\sqrt z),
\]
we obtain
\[
\phi^{(k)}(z)
=
z^{-(k+1)/2}I_{k+1}(2\sqrt z),
\qquad k\geq0.
\]
Substituting this into \eqref{eq:Hankel-Delta}
and factoring $z^{-j/2}$ from row $j$ and
$z^{-(k+1)/2}$ from column $k$, we find
\begin{align*}
\widehat{\tau}_m(z)
&=
\det\left[
z^{-(j+k+1)/2}I_{j+k+1}(2\sqrt z)
\right]_{j,k=0}^{m-1}\\
&=
z^{-m^2/2}
\det\left[
I_{j+k+1}(2\sqrt z)
\right]_{j,k=0}^{m-1}.
\end{align*}
This proves \eqref{eq:intro-bessel}.
Finally, by the defining relation
\eqref{eq:def-tau-v}, we have
\begin{align*}
v(z;m)
&=
z\frac{\d}{\d z}\log\widehat{\tau}_m(z)
-\frac z2\\
&=
z\frac{\d}{\d z}
\log\left(\e^{-z/2}\widehat{\tau}_m(z)\right)\\
&=
z\frac{\d}{\d z}
\log\left(
\e^{-z/2}z^{-m^2/2}
\det\left[
I_{j+k+1}(2\sqrt z)
\right]_{j,k=0}^{m-1}
\right).
\end{align*}
This proves \eqref{eq:intro-v-bessel} and
completes the proof.
\end{proof}

\vspace{.16cm}

\begin{appendix}

\end{appendix}

\bibliographystyle{plain}
\bibliography{references_overleaf}

\end{document}